\documentclass{amsart}

\usepackage{amsmath,amssymb,amsfonts}
\usepackage{graphicx}
\usepackage{caption}
\usepackage{booktabs}
\usepackage{url}
\usepackage{xcolor}
\usepackage{tikz}
\usepackage[colorlinks=true,linkcolor=red,citecolor=blue,urlcolor=green]{hyperref}

\numberwithin{equation}{section}

\theoremstyle{plain}
\newtheorem{theorem}{Theorem}[section]
\newtheorem{proposition}[theorem]{Proposition}
\newtheorem{lemma}[theorem]{Lemma}
\newtheorem{corollary}[theorem]{Corollary}
\newtheorem*{thmA}{Theorem A}
\newtheorem*{thmB}{Theorem B}
\theoremstyle{definition}
\newtheorem{definition}[theorem]{Definition}
\newtheorem{example}[theorem]{Example}
\theoremstyle{remark}
\newtheorem{remark}[theorem]{Remark}

\newcommand{\Wr}{\mathop{\mathrm{Wr}}\nolimits}
\newcommand{\Gr}{\mathrm{Gr}}
\newcommand{\Real}{\mathbb{R}}
\newcommand{\ka}{\kappa}
\newcommand{\Sc}{\mathcal{S}}
\newcommand{\Dc}{\mathcal{D}}
\DeclareMathOperator{\sgn}{sgn}

\title[mKP Gr($N$,$M$)-solitons on a periodic background]{Grassmannian soliton solutions of the modified KP equation on a periodic background}

\author{Guangfu Han$^{1}$, Shilong Huang$^{1}$, Chuanzhong Li$^{1,*}$, Yuhan Zhang$^{1}$}
\thanks{$^{*}$Corresponding author.}
\address{$^{1}$College of Mathematics and Systems Science, Shandong University of Science and Technology, Qingdao 266590, China}
\email{hgf0213@163.com, shilonghhqu@163.com, lichuanzhong@sdust.edu.cn, yuhan\_zhang0905@163.com.}
\date{\today}

\begin{document}

	\begin{abstract}
		We construct soliton solutions of the modified Kadomtsev--Petviashvili (mKP) equation on a periodic background, using Wronskians of Lam\'e functions. As for the KP equation, the solutions are labeled by points of the real Grassmannian $\Gr(N,M)$, and we give a sufficient condition for their regularity in terms of the totally nonnegative Grassmannian. We then describe the patterns of line-solitons and kinks in the $xy$-plane, where a kink connects two different periodic waves whose Miura images agree up to translation. In particular, we show that a line-soliton becomes a table-top soliton, and in the limit a kink, as one of its parameters approaches that of the background. We also discuss the resonant interactions of line-solitons and kinks, and the crossing of a bright and a dark line-soliton.
	\end{abstract}
	
	\maketitle
	
	
	\vspace{0.5mm}
	
	
	\vspace{0.5mm}
	
	\begingroup
	\hypersetup{linkcolor=black}
	\tableofcontents
	\endgroup

	\section{Introduction}\label{sec:intro}
	The soliton solutions of the Kadomtsev--Petviashvili (KP) equation have $\tau$-functions of Wronskian form, built from exponential functions \cite{Sa81,FN83}. A solution is labeled by a point of the real Grassmannian $\Gr(N,M)$, and the regular solutions are parametrized by the totally nonnegative part $\Gr(N,M)_{\ge0}$ \cite{KW13,Po06}. They form web-like patterns with resonant interactions, such as the Y-type soliton \cite{BK03,Ko04,CK09,KW14,Ko17}. These patterns describe resonant interactions of shallow water waves \cite{CK09,Ko10}.

	The modified KP (mKP) equation is related to the KP equation by the Miura transformation \cite{Ko82,KD84,JM83}. We write it as
	\begin{equation}\label{eq:mKP}
		u_t+u_{xxx}-6u^2u_x+6u_x\,\partial_x^{-1}u_y+3\,\partial_x^{-1}u_{yy}=0 .
	\end{equation}
	Its solutions are given by a pair of $\tau$-functions,
	\begin{equation}\label{eq:pair}
		u=\partial_x\log\Big|\frac{\tau_+}{\tau_-}\Big|,\qquad \partial_x^{-1}u_y=\partial_y\log\Big|\frac{\tau_+}{\tau_-}\Big|,
	\end{equation}
	where $\partial_x^{-1}u_{yy}=\partial_y(\partial_x^{-1}u_y)$. The second formula fixes the function of $(y,t)$ left free by $\partial_x^{-1}$. For a nonvanishing real function $f$, we write $\partial_x\log f=\partial_x\log|f|=f_x/f$, and similarly for $y$ and $t$. Adding a constant $c$ to $\partial_x^{-1}u_y$ amounts to the Galilean transformation $x\mapsto x-6ct$. The pair $\tau_\pm$ satisfies the bilinear equations
	\begin{equation}\label{eq:bil}
		(D_y-D_x^2)\,\tau_+\cdot\tau_-=0,\qquad (D_t+D_x^3+3D_xD_y)\,\tau_+\cdot\tau_-=0,
	\end{equation}
	where $D_x,D_y,D_t$ are the Hirota derivatives \cite{Hi04}. The two functions $\tau_\pm$ are KP $\tau$-functions related by a Darboux transformation (DT) \cite{JM83}, and $\tau_-$ gives the KP solution $v=-2\partial_x^2\log\tau_-$, the Miura image of $u$ (Section \ref{sec:pre}).

	On a constant background, the mKP line-solitons were studied in \cite{Ch17,Ch18,LL26}. They are again labeled by points of $\Gr(N,M)$, but total nonnegativity is not enough for regularity. The sign of each term of $\tau_+$ also depends on how many parameters exceed the background value (Example \ref{ex:bd}, Proposition \ref{prop:sharp}).

	Solitons and breathers on elliptic backgrounds are known in $1+1$ dimensions, for the KdV \cite{HMP23,BJT23}, NLS \cite{FLT20}, Gross--Pitaevskii \cite{XY24} and mKdV \cite{CP18,MP24,AP25,PW26} equations. Reductions of an elliptic KP--Toda hierarchy give such solutions for the Toda lattice, sine-Gordon and NLS equations, including sine-Gordon kinks on an elliptic background \cite{SF26b}. For the KP equation, solitons on an elliptic background were built from Lam\'e functions \cite{LZ22,Ka23,LSZ25,HZL26} and from vertex operators \cite{LZ22,Na23}, and a quasi-periodic background was treated in \cite{Ko24}. The $\tau$-functions of an elliptic mKP hierarchy were obtained in \cite{SF26}. To our knowledge, the regularity and the two-dimensional interaction patterns of mKP solitons on periodic backgrounds have not yet been studied systematically.

	Extending the Grassmannian construction to a periodic background raises two questions specific to the mKP equation. The first concerns regularity. On the Lam\'e background, every point of $\Gr(N,M)_{\ge0}$ gives a regular KP soliton, since all nonzero terms of $\tau_-$ are positive (Remark \ref{rem:reg}(b)). For the mKP soliton, the second function $\tau_+$ brings in signs. \emph{Which conditions on the Grassmannian data and the spectral parameters make the solution regular?} The second question concerns kinks. On a constant background, an mKP kink connects two constant states. \emph{What are the asymptotic states on a periodic background, and how does the Miura transformation relate them?}

	We replace the exponentials by \emph{elliptic exponentials} $\Psi_a$, which are Lam\'e functions on the line $z=x+\omega_2$, where the Lam\'e potential $2\wp(z)$ is real and regular (Section \ref{sec:pre}). Let $L$ be the period, let $a_1<\cdots<a_M$ be points of $(-L,0)$, and let $a_*\in(-L,0)$ be a \emph{reference point}, which fixes the background $u_0^{[a_*]}$. A solution $u$ of \eqref{eq:mKP} is \emph{regular} if it is real-analytic and bounded on $\Real^3$. The key formula is the Wronskian of elliptic exponentials (Lemma \ref{lem:wr}, due to Li and Zhang \cite[Lemma~3.1]{LZ22}),
	\[
	\Wr(\Psi_{a_1},\dots,\Psi_{a_r})=\prod_{j=1}^r\Gamma(a_j)\prod_{1\le i<j\le r}B(a_i,a_j)\;e^{\xi_1+\cdots+\xi_r}\;\frac{\Theta(x+a_1+\cdots+a_r)}{\Theta(x)}.
	\]
	It is an elliptic analogue of the Vandermonde formula. On the line $z=x+\omega_2$, all its factors are positive if $a_1<\cdots<a_r$, and everything below rests on this positivity.

	\begin{thmA}[Theorems \ref{thm:main}, \ref{thm:reg} and Proposition \ref{prop:sharp}]
		For every real $N\times M$ matrix $A$ of rank $N$, the pair $\tau_\pm$ in \eqref{eq:taupm} satisfies \eqref{eq:bil}. Both admit Pl\"ucker-type expansions, in which each Pl\"ucker coordinate $\Delta_I(A)$ is multiplied by a positive function, up to an explicit sign. In $\tau_+$, the terms with $a_*\in\{a_i\}_{i\in I}$ vanish. If $[A]\in\Gr(N,M)_{\ge0}$ and $\tau_+$ has at least one nonvanishing term, all such terms having the same sign (a condition on the position of $a_*$), then the solution is regular. For $[A]\in\Gr(1,M)_{>0}$, the solution is regular if and only if $a_*\notin(a_1,a_M)$.
	\end{thmA}

	As for KP solitons \cite{CK09,Ko17}, we read the shape of a solution from its dominant exponentials. For $[A]\in\Gr(N,M)_{\ge0}$, we have
	\[
	\tau_-=e^{\gamma x^2/2}\sum_Ie^{\ell_I}\,\Theta(x+a_I),\qquad \ell_I=\xi_I+\log(\Delta_I(A)\Gamma_I),\quad a_I=\sum_{i\in I}a_i .
	\]
	The $xy$-plane splits into \emph{dominant regions}, in each of which a single phase $\ell_I$ is the largest.

	\begin{thmB}[Theorem \ref{thm:dom}, Corollary \ref{cor:kink} and Proposition \ref{prop:table}]
		Assume the regularity conditions of Theorem A. In (a) and (b), ``$u$ is $g$'' means that $u-g\to0$ as the distance (in the phases $\ell_I$) from the other dominant regions tends to infinity.\\
		(a) \emph{Backgrounds.} In the dominant region of $I$, $u$ is the background with the phase shift $a_I$, that is, $u_0^{[a_*]}(x+a_I)$, provided that $\ka_i\ne\ka_*$ for all $i\in I$.\\
		(b) \emph{Line-solitons and kinks.} Let $I=I_0\cup\{i\}$ and $J=I_0\cup\{j\}$, with $\ka_k\ne\ka_*$ for $k\in I_0$. Along the boundary $\ell_I=\ell_J$, $u$ is the $[i,j]$-soliton (the $\Gr(1,2)$ solution with $a_i,a_j$), with the phase shift $a_{I_0}$. If $\ka_i,\ka_j\ne\ka_*$, it is a line-soliton, which connects $u_0^{[a_*]}(x+a_I)$ and $u_0^{[a_*]}(x+a_J)$, so it shifts the phase of the background by $a_j-a_i$. If $\ka_i=\ka_*$, it is a kink, which connects $u_0^{[a_*]}$ (mean $\ka_*$) to $u_0^{[a_j]}$ (mean $\ka_j$). The Miura images of these two waves agree up to translation.\\
		(c) \emph{Table-top solitons.} For $\Gr(1,2)$ with $0<\ka_1-\ka_*\ll1$, the line-soliton is a table-top soliton. Its plateau has width $\log\frac{1}{\ka_1-\ka_*}+O(1)$ in the phase variable, and at $\ka_1=\ka_*$ the solution is the kink.
	\end{thmB}

	Thus, for $\Gr(1,M)_{>0}$, kinks appear exactly on the boundary $a_*\in\{a_1,a_M\}$ of the regularity domain. For $\Gr(2,3)_{>0}$, kinks also appear at the interior point $a_*=a_2$, where three of them meet in a Y-shaped junction of periodic waves (Section \ref{sec:gr23}). Paired parameters give $y$-independent solutions, which include breathers of the defocusing mKdV equation on a periodic wave (Remark \ref{rem:mkdv}). These are well studied \cite{MP24,AP25,PW26,SF26}, and we treat them only briefly.

	We start from the KP $\tau$-function $\tau_-$ on the Lam\'e background \cite{LZ22,Ka23,LSZ25} and obtain $\tau_+$ by a DT with $\rho=\Psi_{a_*}$, for arbitrary $A$ (Section \ref{sec:main}). A related Wronskian construction with a discrete shift appears in \cite[Theorem~4.2]{SF26}, which also treats mKdV breathers on elliptic backgrounds (see also \cite{AP25}). In $1+1$ dimensions, kinks on a periodic background are known as kink breathers of the defocusing mKdV equation \cite{AP25,HZL26,SF26} and as kinks of the sine-Gordon equation \cite{SF26b}. To our knowledge, the signed Pl\"ucker expansion of $\tau_+$ and the regularity criterion in terms of $\Gr(N,M)_{\ge0}$ are new. So are, for the mKP equation, the line kinks between two periodic waves on the boundary of the regular set, the table-top solitons that converge to them, and the junctions of kinks. Their constant-background counterparts were studied in \cite{Ch17,Ch18,LL26}.

	The paper is organized as follows. Section \ref{sec:pre} recalls the Lax pair and introduces the Lam\'e potential, the elliptic exponentials, their Wronskian and the periodic waves $u_0^{[a]}$. Section \ref{sec:main} constructs the $\Gr(N,M)$ solutions, proves Theorem A, and introduces the dominant regions and soliton graphs, which give Theorem B(a),(b). Section \ref{sec:ex} treats the table-top solitons (Theorem B(c)), the $\Gr(1,3)$ and $\Gr(2,3)$ solutions, including junctions of kinks, and the O-type solutions in $\Gr(2,4)$. Section \ref{sec:con} contains concluding remarks. Appendix \ref{app:theta} collects formulas for elliptic functions, and Appendix \ref{app:crum} proves the Darboux--Crum lemma.

	\section{Preliminaries}\label{sec:pre}
	\subsection{The bilinear equations and the Lax pair}
	Let $\tau_\pm$ be real-analytic functions of $(x,y,t)$ on an open set on which $\tau_+\tau_-\ne0$. We put 
	\begin{equation}\label{eq:vV}
		\varphi=\frac{\tau_+}{\tau_-},\quad v=-2\partial_x^2\log|\tau_-|,\quad \text{and} \quad V=-2\,\partial_x\partial_y\log|\tau_-| .
	\end{equation}
	Then $V_x=v_y$. The following proposition is standard (see e.g.,\ \cite{JM83,Hi04}). We give a proof for completeness.
	
	\begin{proposition}\label{prop:lax}
		(a) The pair $\tau_\pm$ satisfies the bilinear equations \eqref{eq:bil} if and only if $\varphi$ satisfies
		\begin{equation}\label{eq:lax}
			\varphi_y=\varphi_{xx}-v\,\varphi,\qquad \varphi_t=-4\varphi_{xxx}+6v\,\varphi_x+3(v_x+V)\,\varphi .
		\end{equation}
		(b) If \eqref{eq:lax} holds, then $u=\partial_x\log|\varphi|$ satisfies the mKP equation \eqref{eq:mKP} with $\partial_x^{-1}u_y=\partial_y\log|\varphi|$, and
		\begin{equation}\label{eq:miura}
			v=u_x+u^2-\partial_x^{-1}u_y .
		\end{equation}
	\end{proposition}
	\begin{proof}
		(a) Let $\chi=\log|\tau_-|$. From
		\[
		\exp(\epsilon_1D_x+\epsilon_2D_y+\epsilon_3D_t)\,f\cdot g=f(x+\epsilon_1,y+\epsilon_2,t+\epsilon_3)\,g(x-\epsilon_1,y-\epsilon_2,t-\epsilon_3),
		\]
		with $f=\varphi g$ and $g=\tau_-$, we obtain
		\[
		\begin{aligned}
			&D_y\tau_+\cdot\tau_-=\tau_-^2\varphi_y,\qquad D_t\tau_+\cdot\tau_-=\tau_-^2\varphi_t,\qquad D_x^2\tau_+\cdot\tau_-=\tau_-^2(\varphi_{xx}+2\chi_{xx}\varphi),\\
			&D_x^3\tau_+\cdot\tau_-=\tau_-^2(\varphi_{xxx}+6\chi_{xx}\varphi_x),\qquad D_xD_y\tau_+\cdot\tau_-=\tau_-^2(\varphi_{xy}+2\chi_{xy}\varphi).
		\end{aligned}
		\]
		Since $v=-2\chi_{xx}$, the first equation in \eqref{eq:bil} is equivalent to the first equation in \eqref{eq:lax}. Using the latter in the form $\varphi_{xy}=\varphi_{xxx}+2\chi_{xxx}\varphi+2\chi_{xx}\varphi_x$, we find that the second equation in \eqref{eq:bil} becomes $\varphi_t+4\varphi_{xxx}-6v\varphi_x-3(v_x+V)\varphi=0$, which is the second equation in \eqref{eq:lax}.
		
		(b) Since $\varphi_x/\varphi=u$ and $\varphi_y/\varphi=\partial_x^{-1}u_y$, the first equation in \eqref{eq:lax} gives \eqref{eq:miura}, and the second gives
		\[
		\partial_t\log|\varphi|=-4(u_{xx}+3uu_x+u^3)+6uv+3v_x+3V.
		\]
		Differentiating this in $x$ and using \eqref{eq:miura} and $V_x=v_y$, we see that the terms with $u_x^2$, $uu_{xx}$, $uu_y$ and $u_{xy}$ cancel, and we obtain \eqref{eq:mKP}.
	\end{proof}
	
	\begin{remark}
		Here $v$ is the potential of the Lax pair \eqref{eq:lax} of the KP equation
		\[
		(v_t+v_{xxx}-6vv_x)_x+3v_{yy}=0,
		\]
		$\tau_-$ is its $\tau$-function, and \eqref{eq:miura} is the Miura transformation \cite{Ko82,KD84,JM83}. In this paper, $v$ is a periodic potential dressed by solitons, and $\varphi$ is an eigenfunction of the dressed Lax pair.
	\end{remark}
	
	\subsection{The Lam\'e potential}
	Let $\wp(z)$, $\zeta(z)$ and $\sigma(z)$ be the Weierstrass functions with half-periods $\omega_1>0$ and $\omega_2\in \mathrm{i}\Real_{>0}$ (a rectangular lattice). We put
	\[
	L=2\omega_1,\qquad \alpha=\frac{\pi}{L},\qquad q=e^{\mathrm{i}\pi\omega_2/\omega_1}\in(0,1),\qquad \gamma=\frac{\zeta(\omega_1)}{\omega_1},
	\]
	and we use the Jacobi theta function $\vartheta_4$ \cite[\textsection20.2, \textsection20.5]{DLMF} in the form
	\begin{equation}\label{eq:Theta}
		\Theta(s)=\vartheta_4(\alpha s;q)=1+2\sum_{n=1}^{\infty}(-1)^nq^{n^2}\cos(2n\alpha s),\qquad \Lambda(s)=\frac{\Theta'(s)}{\Theta(s)} .
	\end{equation}
	The function $\Theta$ is positive, even and $L$-periodic, and $\Lambda$ is an odd $L$-periodic function with mean zero, e.g.,
	\[
    \int_{0}^{L}\Lambda(s)\,\mathrm{d}s=\bigl[\ln\Theta(s)\bigr]_{s=0}^{s=L}=\ln\frac{\Theta(L)}{\Theta(0)}=0.
	\]
	We shall also use the rescaled theta function
	\[
	\Theta_1(s)=\vartheta_1(\alpha s;q)=2\sum_{n\ge0}(-1)^nq^{(n+1/2)^2}\sin\big((2n+1)\alpha s\big),
	\]
	which should not be confused with $\Theta$. It is odd and satisfies $\Theta_1(s+L)=-\Theta_1(s)$. It is negative on $(-L,0)$ and positive on $(0,L)$. Its derivatives are taken with respect to $s$, so that $\Theta_1'(s)=\alpha\,\vartheta_1'(\alpha s;q)$. On the horizontal line $z=x+\omega_2$, we have (see \eqref{eq:A-zeta} in Appendix \ref{app:theta})
	\[
	\zeta(x+\omega_2)=(x+\omega_2)\gamma-\mathrm{i}\alpha+\Lambda(x).
	\]
	Then the Lam\'e potential \cite[Ch.~XXIII]{WW27}
	\begin{equation}\label{eq:v0}
		v_0(x)=2\wp(x+\omega_2)=-2\zeta'(x+\omega_2)=-2\gamma-2\Lambda'(x)
	\end{equation}
	is a real-analytic $L$-periodic function of $x$ (Fig.~\ref{fig:bg}(a)). Since $\wp''=6\wp^2-g_2/2$ \cite[(23.3.12)]{DLMF}, we have $v_0'''=24\wp\wp'=6v_0v_0'$, with $\wp=\wp(x+\omega_2)$. So $v_0$ is a stationary solution of the KP equation. Its $\tau$-function is
	\begin{equation}\label{eq:taub}
		\tau_{bg}(x)=e^{\gamma x^2/2}\,\Theta(x),\qquad -2\partial_x^2\log\tau_{bg}=v_0 ,
	\end{equation}
	and $V=-2\partial_x\partial_y\log\tau_{bg}=0$. The subscript $bg$ refers to the periodic background $v_0=2\wp(x+\omega_2)$.
	
	\subsection{Elliptic exponentials}
	For $a\in(-L,0)$, we define
	\begin{equation}\label{eq:Psi}
		\Psi_a(x,y,t)=\Gamma(a)\,e^{\xi(a)}\,\frac{\Theta(x+a)}{\Theta(x)},\qquad \xi(a)=\ka(a)\,x+\beta(a)\,y+\Omega(a)\,t,
	\end{equation}
	where
	\begin{equation}\label{eq:kbO}
		\ka(a)=\gamma a-\zeta(a),\qquad \beta(a)=\wp(a),\qquad \Omega(a)=-2\wp'(a),\qquad \Gamma(a)=\frac{\Theta(0)}{\Theta(a)} .
	\end{equation}
	Up to a constant factor, $\Psi_a$ is the Hermite solution $\sigma(z+a)\,e^{-\zeta(a)z}/(\sigma(z)\sigma(a))$ of the Lam\'e equation $f''=(2\wp(z)+\wp(a))f$ \cite[\S23.7]{WW27}, restricted to the line $z=x+\omega_2$ and multiplied by $e^{\beta y+\Omega t}$ (see \eqref{eq:A-hermite}). The theta-function forms of \eqref{eq:kbO} are given in \eqref{eq:A-kbO}. The same functions are used for KP solitons on an elliptic background in \cite{LZ22,Ka23,LSZ25}. We call $\Psi_a$ an \emph{elliptic exponential}. We also define the $L$-periodic function
	\begin{equation}\label{eq:Ma}
		u_0^{[a]}(s):=\ka(a)+\Lambda(s+a)-\Lambda(s).
	\end{equation}
	It gives the periodic waves of Section \ref{sec:waves}.
	
	\begin{lemma}\label{lem:psi}
		For $a\in(-L,0)$, the following hold.\\
		(a) $\Psi_a>0$, $\partial_x\log\Psi_a=u_0^{[a]}(x)$, and $\Psi_a(x+L,y,t)=e^{\ka(a)L}\,\Psi_a(x,y,t)$.\\
		(b) $\Psi_a$ satisfies the Lax pair \eqref{eq:lax} with $v=v_0$ and $V=0$, that is,
		\begin{equation}\label{eq:lax0}
			\partial_y\Psi=\mathcal B_2\Psi,\quad \partial_t\Psi=\mathcal B_3\Psi,\qquad \mathcal B_2=\partial_x^2-v_0,\quad \mathcal B_3=-4\partial_x^3+6v_0\,\partial_x+3v_0' .
		\end{equation}
	\end{lemma}
	\begin{proof}
		(a) Since $\Gamma(a)>0$ and $\Theta>0$, \eqref{eq:Psi} gives $\Psi_a>0$. Taking the logarithm of \eqref{eq:Psi} and differentiating, we obtain
		\[
		\partial_x\log\Psi_a=\ka(a)+\Lambda(x+a)-\Lambda(x)=u_0^{[a]}(x).
		\]
		The quasi-periodicity follows from $\Theta(x+L+a)=\Theta(x+a)$ and $\Theta(x+L)=\Theta(x)$, since $\xi(a)$ increases by $\ka(a)L$ when $x$ is replaced by $x+L$. Thus $\Psi_a$ is in general not periodic: it is multiplied by $e^{\ka(a)L}$ when $x$ is shifted by one period.
		
		(b) Let $z=x+\omega_2$. By \eqref{eq:A-zeta}, i.e.\ $\zeta(x+\omega_2)=\gamma(x+\omega_2)-\mathrm{i}\alpha+\Lambda(x)$, we have
		\[
		u_0^{[a]}(x)=\gamma a-\zeta(a)+\Lambda(x+a)-\Lambda(x)=\zeta(z+a)-\zeta(z)-\zeta(a).
		\]
		Hence $\partial_xu_0^{[a]}=\wp(z)-\wp(z+a)$, and the Frobenius--Stickelberger identity \eqref{eq:A-fs} gives
		\[
		\frac{\partial_x^2\Psi_a}{\Psi_a}=\partial_xu_0^{[a]}+\big(u_0^{[a]}\big)^2=2\wp(z)+\wp(a)=v_0+\beta(a).
		\]
		Since $\partial_y\Psi_a=\beta(a)\Psi_a$, this is the first equation of \eqref{eq:lax0}. Differentiating it, we obtain $\partial_x^3\Psi_a=v_0'\Psi_a+(v_0+\beta)\partial_x\Psi_a$, and hence
		\[
		\begin{aligned}
			\mathcal B_3\Psi_a=\big\{(2v_0-4\beta)u_0^{[a]}-v_0'\big\}\Psi_a=\big\{4(\wp(z)-\wp(a))u_0^{[a]}-2\wp'(z)\big\}\Psi_a
			=-2\wp'(a)\Psi_a=\partial_t\Psi_a,
		\end{aligned}
		\]
		where we used the addition formula \eqref{eq:A-add} in the form $2(\wp(z)-\wp(a))\,u_0^{[a]}=\wp'(z)-\wp'(a)$.
	\end{proof}
	\begin{remark}
		Thus $\ka(a)$ is the Floquet exponent of $\Psi_a$. Since $\Theta$, $\wp$ and $\wp'$ are $L$-periodic and $\zeta(a+L)=\zeta(a)+\gamma L$, we have
		\[
		\ka(a+L)=\gamma(a+L)-\zeta(a+L)=\gamma a+\gamma L-\zeta(a)-\gamma L=\ka(a).
		\]
		Hence $\Psi_{a+L}=\Psi_a$, and the parameter $a$ may be regarded as a point of the circle $\Real/L\mathbb{Z}$ with the pole $a=0$ removed. The pair $(\beta,\Omega)$ lies on the elliptic curve $\Omega^2=4(4\beta^3-g_2\beta-g_3)$ \cite[(23.3.10)]{DLMF}, where $g_2,g_3$ are the invariants of $\wp$. This curve replaces the cuspidal cubic $\Omega^2=16\beta^3$, on which $(\beta,\Omega)=(\ka^2,-4\ka^3)$ lies for KP solitons.
	\end{remark}
	
		We now collect the properties of the functions $\kappa$, $\beta$ and $\Omega$ in \eqref{eq:kbO}.
	
	\begin{lemma}\label{lem:kbO}
		(a) The function $\ka(a)$ is strictly increasing on $(-L,0)$,
		with $\ka(a)\to-\infty$ as $a\to-L^+$ and $\ka(a)\to+\infty$ as $a\to0^-$. Hence $\ka$ is a bijection from $(-L,0)$ onto $\Real$.\\
		(b) We have $\ka(-L-a)=-\ka(a)$, $\beta(-L-a)=\beta(a)$ and $\Omega(-L-a)=-\Omega(a)$. In particular, $\ka(-L/2)=\Omega(-L/2)=0$ and $\beta(-L/2)=\wp(\omega_1)$.\\
		(c) We have $\beta(a)\ge\wp(\omega_1)$, with equality only at $a=-L/2$, and $\Omega(a)<0$ for $a\in(-L/2,0)$.\\
		(d) As a function of $\ka\in\Real$, $\beta$ is strictly convex. More precisely, $d^2\beta/d\ka^2>0$ for every $a\in(-L,0)$. Consequently, for $-L<a_1<a_2<a_3<0$,
		\[
		\frac{\beta(a_2)-\beta(a_1)}{\ka(a_2)-\ka(a_1)}
		<
		\frac{\beta(a_3)-\beta(a_1)}{\ka(a_3)-\ka(a_1)}
		<
		\frac{\beta(a_3)-\beta(a_2)}{\ka(a_3)-\ka(a_2)}.
		\]
		The behavior of $\ka$, $\beta$ and $\Omega$ on $(-L,0)$ is summarized in Table~\ref{tab:kbO}.
	\end{lemma}
	
	\begin{table}[ht]
		\centering
		\caption{Behavior of the functions $\ka$, $\beta$ and
			$\Omega$ on $(-L,0)$, where $e_1=\wp(\omega_1)$.}
		\label{tab:kbO}
		\begin{tabular}{cccc}
			\toprule
			$a$ & $\ka(a)$ & $\beta(a)$ & $\Omega(a)$\\
			\midrule
			$a\to-L^+$ & $\to-\infty$ & $\to+\infty$ & $\to+\infty$\\
			$-L<a<-L/2$ & negative, strictly increasing
			& strictly decreasing & positive\\
			$a=-L/2$ & $0$ & minimum $e_1$ & $0$\\
			$-L/2<a<0$ & positive, strictly increasing
			& strictly increasing & negative\\
			$a\to0^-$ & $\to+\infty$ & $\to+\infty$ & $\to-\infty$\\
			\bottomrule
		\end{tabular}
	\end{table}
	
	\begin{proof}
		(a) Since $\Lambda$ is $L$-periodic with zero mean,
		the mean of $u_0^{[a]}$ over one period is $\ka(a)$.
		Thus $\ka(a)$ is both the Floquet exponent of $\Psi_a$
		and the mean of the periodic wave $u_0^{[a]}$.
		Taking the mean of \eqref{eq:two} over one period and
		using the positivity of its right-hand side, we obtain
		$\ka(b)-\ka(a)>0$ for $-L<a<b<0$.
		As $a\to0^-$, the asymptotic relation $\zeta(a)\sim1/a$
		gives $\ka(a)\sim-1/a\to+\infty$.
		Similarly, as $a\to-L^+$, the periodicity of $\ka$ gives
		$\ka(a)=\ka(a+L)\sim-1/(a+L)\to-\infty$.
		Since the real poles of $\zeta$ lie in $L\mathbb{Z}$,
		$\ka$ is real-analytic on $(-L,0)$.
		Its strict monotonicity and the above limits therefore
		imply, by the intermediate value theorem, that $\ka$
		is a bijection from $(-L,0)$ onto $\Real$.
		
		(b) The function $\wp$ is even, $\wp'$ is odd, and both
		are $L$-periodic. Since $\zeta$ is odd and satisfies
		$\zeta(z+L)=\zeta(z)+\gamma L$, we have
		\[
		\begin{aligned}
			\ka(-L-a)
			&=-\gamma L-\gamma a+\zeta(a)+\gamma L
			=-\ka(a),\\
			\beta(-L-a)
			&=\wp(-L-a)=\wp(-a)=\wp(a)=\beta(a),\\
			\Omega(-L-a)
			&=-2\wp'(-L-a)=-2\wp'(-a)
			=2\wp'(a)=-\Omega(a).
		\end{aligned}
		\]
		Setting $a=-L/2$ in the first and third identities gives
		$\ka(-L/2)=\Omega(-L/2)=0$.
		Moreover, $\beta(-L/2)=\wp(-\omega_1)=\wp(\omega_1)=e_1$.
		
		(c) We have $\wp'<0$ on $(0,\omega_1)$, since
		$\wp'(x)\sim-2/x^3$ as $x\to0^+$ and the only zeros
		of $\wp'$ modulo the lattice are the half-periods.
		Hence $\wp$ decreases strictly from $+\infty$ to
		$\wp(\omega_1)$ on $(0,\omega_1]$.
		By the evenness and $L$-periodicity of $\wp$,
		$\beta(a)=\wp(a+L)$ is strictly decreasing on
		$(-L,-L/2]$, whereas $\beta(a)=\wp(-a)$ is strictly
		increasing on $[-L/2,0)$.
		It follows that $\beta(a)\ge\beta(-L/2)=\wp(\omega_1)$,
		with equality only at $a=-L/2$.
		Similarly, $\wp'(a)=\wp'(a+L)<0$ on $(-L,-L/2)$ and
		$\wp'(a)=-\wp'(-a)>0$ on $(-L/2,0)$.
		Thus $\Omega=-2\wp'$ is positive on $(-L,-L/2)$ and
		negative on $(-L/2,0)$.
		Finally, the asymptotic relations $\wp(a)\sim a^{-2}$
		and $\wp'(a)\sim-2a^{-3}$ as $a\to0$ give
		$\beta(a)\to+\infty$ and $\Omega(a)\to-\infty$
		as $a\to0^-$.
		By $L$-periodicity, $\beta(a)\to+\infty$ and
		$\Omega(a)\to+\infty$ as $a\to-L^+$.
		This proves (c) and completes the verification of
		Table~\ref{tab:kbO}.
		
		(d) Let $e_2=\wp(\omega_1+\omega_2)$ and
		$e_3=\wp(\omega_2)$. Then
		\[
		(\wp')^2=4(\wp-e_1)(\wp-e_2)(\wp-e_3)
		\]
		by \cite[(23.3.9), (23.3.11)]{DLMF}, and
		$e_1>e_2>e_3$ for a rectangular lattice
		\cite[(23.5.1)]{DLMF}.
		Note that our $\omega_2$ corresponds to $\omega_3$
		in \cite{DLMF}.
		Setting $x=L/2$ in \eqref{eq:v0}, we obtain
		\[
		\gamma+e_2=-\Lambda'(L/2)
		=-\frac{\Theta''(L/2)}{\Theta(L/2)}>0,
		\]
		since $\Theta'(L/2)=0$ and
		$\Theta''(L/2)=-8\alpha^2\sum_{n\ge1}n^2q^{n^2}<0$
		by \eqref{eq:Theta}.
		Here $\wp(a)\ge e_1$ by (c).
		Then $\ka'(a)=\gamma+\wp(a)>\wp(a)-e_2>0$, and hence
		\[
		\frac{d\beta}{d\ka}=\frac{\wp'(a)}{\gamma+\wp(a)},
		\qquad
		\frac{d^2\beta}{d\ka^2}
		=\frac{\wp''(a)(\gamma+\wp(a))-\wp'(a)^2}{(\gamma+p)^3},
		\]
		where $\wp''(a)=2\big\{(\wp(a)-e_2)(\wp(a)-e_3)
		+(\wp(a)-e_1)(\wp(a)-e_3)+(\wp(a)-e_1)(\wp(a)-e_2)\big\}$. Since $\wp''(a)>0$ and $\gamma+\wp(a)>\wp(a)-e_2$, the numerator of the second derivative satisfies
		\[
		\begin{aligned}
			&\wp''(a)(\gamma+\wp(a))-\wp'(a)^2>\wp''(a)(\wp(a)-e_2)
			-4(\wp(a)-e_1)(\wp(a)-e_2)(\wp(a)-e_3)\\
			&\quad=2(\wp(a)-e_2)\big\{(e_1-e_2)(\wp(a)-e_3)
			+(\wp(a)-e_1)(\wp(a)-e_2)\big\}>0.
		\end{aligned}
		\]
		Thus $d^2\beta/d\ka^2>0$ on $(-L,0)$.
		The stated inequalities for the slopes follow from
		the strict convexity of $\beta$ as a function of $\ka$
		and the ordering $\ka(a_1)<\ka(a_2)<\ka(a_3)$.
	\end{proof}
	
	\subsection{The Wronskian of elliptic exponentials}
	The following identity is the key to our construction. In terms of the $\sigma$-function, it is the classical identity
	\begin{equation}\label{eq:chi}
		\zeta(z_1)+\zeta(z_2)+\zeta(z_3)-\zeta(z_1+z_2+z_3)=\frac{\sigma(z_1+z_2)\,\sigma(z_2+z_3)\,\sigma(z_3+z_1)}{\sigma(z_1)\,\sigma(z_2)\,\sigma(z_3)\,\sigma(z_1+z_2+z_3)}
	\end{equation}
	(see e.g.,\ \cite[(A.10)]{LZ22}) with $z_1=a$, $z_2=-b$ and $z_3=z+b$. We restate it on the horizontal line, where it takes a real form, and include a short proof for completeness.
	
	\begin{lemma}[Two-point identity]\label{lem:two}
		For real $a\ne b$ with $a,b\in(-L,0)$,
		\begin{equation}\label{eq:two}
			u_0^{[b]}(s)-u_0^{[a]}(s)=B(a,b)\,\frac{\Theta(s)\,\Theta(s+a+b)}{\Theta(s+a)\,\Theta(s+b)},\qquad B(a,b)=\frac{\Theta_1'(0)\,\Theta_1(b-a)}{\Theta_1(a)\,\Theta_1(b)} .
		\end{equation}
		In particular, if $-L<a<b<0$, then $B(a,b)>0$, and $u_0^{[b]}(s)>u_0^{[a]}(s)$ for all $s$  (see Fig. \ref{fig:bg} (b)).
	\end{lemma} 
	\begin{proof}
		Let
		\[
		\Phi(z)=\frac{\sigma(b-a)\,\sigma(z)\,\sigma(z+a+b)}{\sigma(a)\,\sigma(b)\,\sigma(z+a)\,\sigma(z+b)} .
		\]
		By the quasi-periodicity $\sigma(z+2\omega_j)=-e^{2\zeta(\omega_j)(z+\omega_j)}\sigma(z)$, $j=1,2$, the exponential factors coming from the numerator and from the denominator cancel, since $z+(z+a+b)=(z+a)+(z+b)$; hence $\Phi(z+2\omega_j)=\Phi(z)$, and $\Phi$ is an elliptic function. Since $\zeta(z+2\omega_j)=\zeta(z)+2\zeta(\omega_j)$, the function $\zeta(z+b)-\zeta(z+a)+\zeta(a)-\zeta(b)$ is elliptic as well. Both functions have simple poles only at $z=-a$ and $z=-b$ (modulo the lattice), with residues $-1$ and $1$, respectively, and both vanish at $z=0$. Hence their difference is an elliptic function without poles, i.e.\ a constant, and this constant is zero. Thus
		\begin{equation}\label{eq:eq}
			\zeta(z+b)-\zeta(z+a)+\zeta(a)-\zeta(b)=\Phi(z),
		\end{equation}
		which is \eqref{eq:chi}.
		
		We now set $z=s+\omega_2$. By \eqref{eq:A-zeta} and \eqref{eq:kbO}, the left-hand side of \eqref{eq:eq} becomes
		\[
		\gamma(b-a)+\Lambda(s+b)-\Lambda(s+a)+\zeta(a)-\zeta(b)=\ka(b)-\ka(a)+\Lambda(s+b)-\Lambda(s+a)=u_0^{[b]}(s)-u_0^{[a]}(s).
		\]
		On the right-hand side, the second formula in \eqref{eq:A-zeta} gives
		\[
		\frac{\sigma(z)\,\sigma(z+a+b)}{\sigma(z+a)\,\sigma(z+b)}=e^{\gamma ab}\,\frac{\Theta(s)\,\Theta(s+a+b)}{\Theta(s+a)\,\Theta(s+b)},
		\]
		since the terms linear in $z$ and the phase factors $e^{-\mathrm{i}\alpha(\cdot)}$ cancel, and \eqref{eq:A-sigma} gives $e^{\gamma ab}\,\sigma(b-a)/(\sigma(a)\sigma(b))=B(a,b)$. This proves \eqref{eq:two}.
		
		If $-L<a<b<0$, then $b-a\in(0,L)$, so that $\Theta_1(b-a)>0$, while $\Theta_1(a),\Theta_1(b)<0$ and $\Theta_1'(0)>0$; hence $B(a,b)>0$. Since $\Theta>0$, the right-hand side of \eqref{eq:two} is then positive, and $u_0^{[b]}>u_0^{[a]}$.
	\end{proof}

	By Lemma \ref{lem:kbO}(a), we can use $\ka_j=\ka(a_j)$ as parameters, as for KP solitons. The ordering $a_1<\cdots<a_M$ is equivalent to $\ka_1<\cdots<\ka_M$. Recall that the Wronskian of $f_1,\dots,f_r$ is $\Wr(f_1,\dots,f_r)=\det\big(\partial_x^{i-1}f_j\big)_{1\le i,j\le r}$. The following lemma is the formula of Li and Zhang \cite[Lemma~3.1]{LZ22}, restated on the horizontal line. In \cite{LZ22} it is derived from the Frobenius--Stickelberger determinant \cite{FS77,FS80}. We give a short direct proof based on Lemma \ref{lem:two}.
	
\begin{lemma}[Wronskian of elliptic exponentials
	{\cite[Lemma~3.1]{LZ22}}]\label{lem:wr} For distinct $a_1,\dots,a_r\in(-L,0)$, we have
	\begin{equation}\label{eq:wr}
		\Wr(\Psi_{a_1},\dots,\Psi_{a_r})
		=\prod_{j=1}^r\Gamma(a_j)
		\prod_{1\le i<j\le r}B(a_i,a_j)\;
		e^{\xi_1+\cdots+\xi_r}\;
		\frac{\Theta(x+a_1+\cdots+a_r)}{\Theta(x)},
	\end{equation}
	where $\xi_j=\xi(a_j)=\ka(a_j)x+\beta(a_j)y+\Omega(a_j)t$. In particular, the Wronskian is positive whenever $a_1<\cdots<a_r$.
\end{lemma}

\begin{proof}
	All Wronskians are taken with respect to $x$, with $y$ and $t$ held fixed. We use the following two standard identities (see, e.g., \cite{MS91})
	\[
	\begin{aligned}
		\Wr(fg_1,\dots,fg_n)
		=f^n\,\Wr(g_1,\dots,g_n),\quad \text{and} \quad
		\Wr(h_1,\dots,h_r)
		=h_1^r\,\Wr\big((h_2/h_1)_x,\dots,(h_r/h_1)_x\big),
	\end{aligned}
	\]
	where $h_1\ne0$ in the second identity. The first follows from the Leibniz rule, since the vector $(\partial_x^i(fg))_{0\le i<n}$ is obtained from $(\partial_x^ig)_{0\le i<n}$ by multiplication by a lower triangular matrix whose diagonal entries are all equal to $f$. The second follows by applying the first identity with $f=h_1$ to $1,h_2/h_1,\dots,h_r/h_1$ and expanding $\Wr(1,h_2/h_1,\dots,h_r/h_1)$ along its first column.
	
	We proceed by induction on $r$. The case $r=1$ follows from \eqref{eq:Psi}, with the empty product understood to be $1$. Set $h_j=\Psi_{a_j}$ and note that $h_1>0$. Since $\partial_x\log h_j=u_0^{[a_j]}$ by Lemma~\ref{lem:psi}(a), Lemma~\ref{lem:two} and \eqref{eq:Psi} give, for $k=2,\dots,r$,
	\[
	\begin{aligned}
		\Big(\frac{h_k}{h_1}\Big)_x
		=\big(u_0^{[a_k]}-u_0^{[a_1]}\big)
		\frac{h_k}{h_1}
		=\frac{B(a_1,a_k)\,\Gamma(a_k)\,e^{\xi_k}\,
			\Theta(x+a_1+a_k)}
		{h_1(x)\,\Theta(x+a_1)}=B(a_1,a_k)\,e^{-\ka(a_k)a_1}\,
		\frac{h_k(x+a_1)}{h_1(x)},
	\end{aligned}
	\]
	where $h_k(x+a_1)$ denotes a shift in $x$ only. The factor $e^{-\ka(a_k)a_1}$ arises from the identity $\xi_k(x+a_1,y,t)=\xi_k(x,y,t)+\ka(a_k)a_1$. For $r=2$, this already gives \eqref{eq:wr}, since $\Wr(h_1,h_2)=h_1^2\,(h_2/h_1)_x$.
	
	In general, we apply the second Wronskian identity, factor the constants $B(a_1,a_k)\,e^{-\ka(a_k)a_1}$ out of the corresponding columns, and then apply the first identity with $f=1/h_1$ and $n=r-1$. Since $h_1^r\,h_1^{-(r-1)}=h_1$ and $\partial_x$ commutes with the shift $x\mapsto x+a_1$, we obtain the recursion
	\[
	\Wr(h_1,\dots,h_r)(x)
	=h_1(x)\Big(\prod_{k=2}^rB(a_1,a_k)\Big)
	e^{-a_1\sum_{k=2}^r\ka(a_k)}\,
	\Wr(h_2,\dots,h_r)(x+a_1),
	\]
	where $\Wr(h_2,\dots,h_r)(x+a_1)$ denotes the Wronskian of the shifted functions $h_k(x+a_1)$, $k=2,\dots,r$.
	
	By the induction hypothesis, $\Wr(h_2,\dots,h_r)(x+a_1)$ is given by \eqref{eq:wr} with the parameters $a_2,\dots,a_r$ and with $x$ replaced by $x+a_1$. To complete the induction, we make the following three observations. First, the shift replaces $e^{\xi_2+\cdots+\xi_r}$ by $e^{\xi_2+\cdots+\xi_r}\,e^{a_1\sum_{k=2}^r\ka(a_k)}$, and the latter exponential factor cancels $e^{-a_1\sum_{k=2}^r\ka(a_k)}$. Second, by \eqref{eq:Psi},
	\[
	h_1(x)\,
	\frac{\Theta(x+a_1+\cdots+a_r)}{\Theta(x+a_1)}
	=\Gamma(a_1)\,e^{\xi_1}\,
	\frac{\Theta(x+a_1+\cdots+a_r)}{\Theta(x)}.
	\]
	Third, the factors $B(a_1,a_k)$, $k=2,\dots,r$, together with $\prod_{2\le i<j\le r}B(a_i,a_j)$ from the induction hypothesis, yield $\prod_{1\le i<j\le r}B(a_i,a_j)$. This proves \eqref{eq:wr}.
	
	Finally, $\Gamma(a_j)>0$ and $\Theta>0$. Since $\Theta_1$ is odd, $B(b,a)=-B(a,b)$. It therefore follows from Lemma~\ref{lem:two} that $B(a_i,a_j)$ has the same sign as $a_j-a_i$.
	Hence
	\[
	\sgn\Wr(\Psi_{a_1},\dots,\Psi_{a_r})
	=\prod_{1\le i<j\le r}\sgn(a_j-a_i).
	\]
	In particular, the Wronskian never vanishes and is positive whenever $a_1<\cdots<a_r$.
\end{proof}

\begin{remark}\label{rem:vdm}
	Formula \eqref{eq:wr} is an elliptic analogue of the Vandermonde formula
	\[
	\Wr(e^{\xi_1},\dots,e^{\xi_r})
	=\prod_{i<j}(\ka_j-\ka_i)\,e^{\xi_1+\cdots+\xi_r}
	\]
	for linear phases $\xi_j=\ka_jx+\beta_jy+\Omega_jt$ \cite{Ko17}. The factors $\ka_j-\ka_i$ are replaced by $B(a_i,a_j)$, and an additional factor $\Theta(x+a_1+\cdots+a_r)/\Theta(x)$ appears. As $q\to0$, with the real period fixed and the length of the imaginary half-period tending to infinity, we have $\Theta\to1$, $\Gamma\to1$ and $	\ka(a)\to\ka_0(a):=-\alpha\cot(\alpha a)$, $\beta(a)\to\ka_0(a)^2+\tfrac23\alpha^2$, $\Omega(a)\to-4\ka_0(a)^3-4\alpha^2\ka_0(a)$ and $	B(a,b)\to\ka_0(b)-\ka_0(a)$. Thus \eqref{eq:wr} reduces to the Vandermonde formula. The limiting constant potential $v_0\to-2\alpha^2/3$ merely shifts $\beta$ by $2\alpha^2/3$ and $\Omega$ by $-4\alpha^2\ka_0$. These limits follow from \eqref{eq:A-kbO} and the asymptotic relation $\Theta_1(s)\sim2q^{1/4}\sin(\alpha s)$.
\end{remark}
	
	\subsection{The periodic waves}\label{sec:waves}
	For $b\in(-L,0)$, by \eqref{eq:Ma} and Lemma \ref{lem:psi}(a), we have
	\begin{equation}\label{eq:u0b}
		u_0^{[b]}(x)=\partial_x\log\Psi_b=\ka(b)+\Lambda(x+b)-\Lambda(x).
	\end{equation}
	By Lemma \ref{lem:psi} and Proposition \ref{prop:lax}(b) (with $\tau_+=\tau_{bg}\Psi_b$ and $\tau_-=\tau_{bg}$), $u_0^{[b]}$ is a stationary, $L$-periodic, regular solution of \eqref{eq:mKP} with mean $\ka(b)$. Here $\partial_x^{-1}u_y=\partial_y\log\Psi_b=\wp(b)$ is a constant, and \eqref{eq:miura} gives $\partial_xu_0^{[b]}+(u_0^{[b]})^2-\wp(b)=v_0$. So the Miura transformation maps the whole one-parameter family of periodic waves $u_0^{[b]}$ to the single potential $v_0$. This fact will be important for the kinks.
	
\begin{figure}[htbp]
		\centering
		\includegraphics[height=3.92cm,width=14cm]{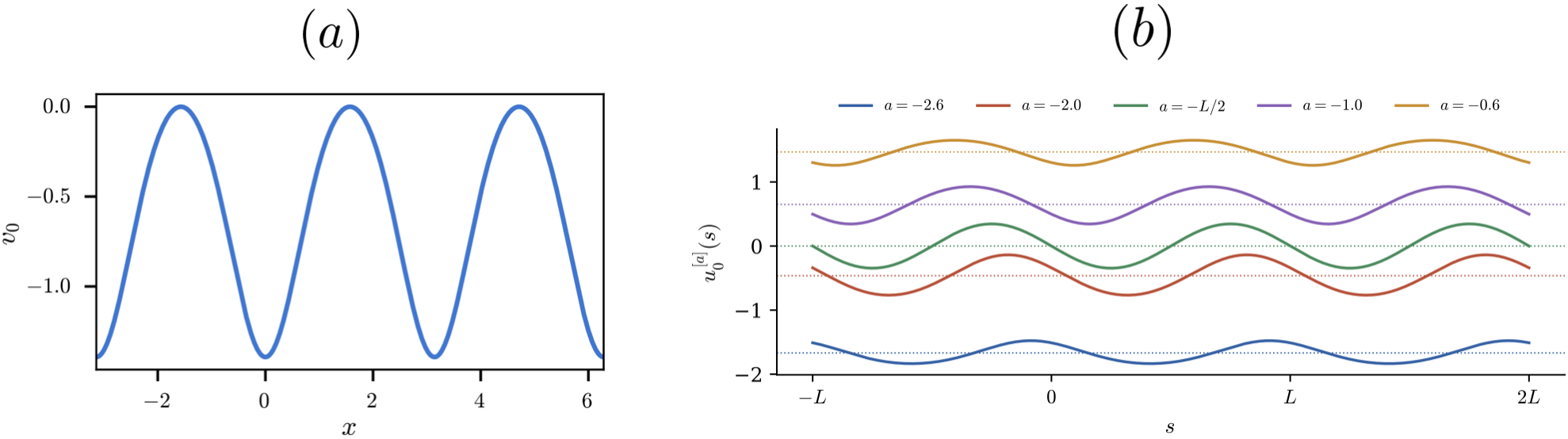}
		\caption{The periodic background for the square lattice ($L=\pi$, $q=e^{-\pi}$). (a) The Lam\'e potential $v_0$ of \eqref{eq:v0}. (b) The periodic waves $u_0^{[a]}(s)=\ka(a)+\Lambda(s+a)-\Lambda(s)$ for several values of $a$. The dashed lines are their means $\ka(a)$. A larger value of $a$ gives a higher curve, and no two curves intersect, by the two-point identity (Lemma \ref{lem:two}).}
		\label{fig:bg}
	\end{figure}

	We fix a reference point $a_*\in(-L,0)$, and put $\rho=\Psi_{a_*}$, $\ka_*=\ka(a_*)$ and $\beta_*=\beta(a_*)=\wp(a_*)$. The \emph{background} of our solutions is
	\begin{equation}\label{eq:u0}
		u_0^{[a_*]}(x)=\ka_*+\Lambda(x+a_*)-\Lambda(x).
	\end{equation}
	For $a_*=-L/2$, we have $\ka_*=0$ by Lemma \ref{lem:kbO} (b), and $u_0^{[a_*]}(x)=\Lambda(x-L/2)-\Lambda(x)$ is an odd function with mean zero. Figure \ref{fig:bg}(b) shows the periodic waves $u_0^{[a]}$ for several values of $a$. Each of them is the background $u_0^{[a_*]}$ for the choice $a_*=a$.
	
	\section{\texorpdfstring{$\Gr(N,M)$}{Gr(N,M)} solutions on the periodic background}\label{sec:main}
	\subsection{The Wronskian solutions}
	Let $a_1<a_2<\cdots<a_M$ be points of $(-L,0)$. We allow one of them to coincide with the reference point $a_*$. This case gives the kinks. Let $A=(A_{kj})$ be a real $N\times M$ matrix of rank $N$ with $1\le N<M$. We consider the functions
	\begin{equation}\label{eq:F}
		F_k=\sum_{j=1}^MA_{kj}\,\Psi_{a_j},\qquad k=1,\dots,N,
	\end{equation}
	and the Wronskians
	\begin{equation}\label{eq:GH}
		G_N=\Wr(F_1,\dots,F_N),\qquad H_N=\Wr(F_1,\dots,F_N,\rho),
	\end{equation}
	where 
	\[
	\rho=\Psi_{a_*}=\Gamma(a_*)\,e^{\xi(a_*)}\,\frac{\Theta(x+a_*)}{\Theta(x)},\qquad \xi(a_*)=\ka(a_*)\,x+\beta(a_*)\,y+\Omega(a_*)\,t.
	\]
	For KP solitons, the Wronskian of the functions \eqref{eq:F}, with exponential functions in place of $\Psi_{a_j}$, gives the $\tau$-function \cite{Ko17}. Here we define
	\begin{equation}\label{eq:taupm}
		\tau_-=\tau_{bg}\,G_N,\qquad \tau_+=\tau_{bg}\,H_N,
	\end{equation}
	with $\tau_{bg}$ as in \eqref{eq:taub}. The following lemma is the Darboux--Crum theorem \cite{Cr55} for the Lax pair of the KP equation, due to Matveev (see \cite{MS91}). A self-contained proof is given in Appendix \ref{app:crum}.
	
	\begin{lemma}\label{lem:crum}
		Let $f_1,\dots,f_N,f$ be solutions of \eqref{eq:lax0}, and let $U$ be an open set on which $\Wr(f_1,\dots,f_N)\ne0$. Then on $U$, the function $\varphi=\Wr(f_1,\dots,f_N,f)/\Wr(f_1,\dots,f_N)$ satisfies the Lax pair \eqref{eq:lax} with
		\[
		v=v_0-2\partial_x^2\log|\Wr(f_1,\dots,f_N)|,\qquad V=-2\partial_x\partial_y\log|\Wr(f_1,\dots,f_N)| .
		\]
	\end{lemma}
	
	\begin{theorem}\label{thm:main}
		The pair $\tau_\pm$ in \eqref{eq:taupm} satisfies the bilinear equations \eqref{eq:bil} on $\Real^3$. Hence
		\begin{equation}\label{eq:sol}
			u=\partial_x\log\Big|\frac{\tau_+}{\tau_-}\Big|
		\end{equation}
		gives a solution of the mKP equation \eqref{eq:mKP}, with $\partial_x^{-1}u_y=\partial_y\log|\tau_+/\tau_-|$, on the set where $\tau_+\tau_-\ne0$. The corresponding solution of the KP equation is
		\[
		v=-2\partial_x^2\log|\tau_-|=v_0-2\partial_x^2\log|G_N|.
		\]
	\end{theorem}
	\begin{proof}
		By Lemma \ref{lem:psi}, the functions $F_k$ and $\rho$ satisfy the linear equations \eqref{eq:lax0}. Lemma \ref{lem:crum} with $f=\rho$ shows that $\varphi=H_N/G_N=\tau_+/\tau_-$ satisfies \eqref{eq:lax} with $v=v_0-2\partial_x^2\log|G_N|$ and $V=-2\partial_x\partial_y\log|G_N|$. By \eqref{eq:taub}, these are equal to $-2\partial_x^2\log|\tau_-|$ and $-2\partial_x\partial_y\log|\tau_-|$, since $\tau_{bg}$ does not depend on $y$. Then Proposition \ref{prop:lax} (a) gives \eqref{eq:bil} on the set $\{\tau_+\tau_-\ne0\}$. The left-hand sides of \eqref{eq:bil} are real-analytic on $\Real^3$. If $\tau_+\tau_-\not\equiv0$, this set is dense, and \eqref{eq:bil} holds everywhere by continuity. If $\tau_+\equiv0$ or $\tau_-\equiv0$, \eqref{eq:bil} holds trivially. Proposition \ref{prop:lax}(b) gives the rest.
	\end{proof}
	
	For $N=0$, that is, $G_0=1$ and $H_0=\rho$, \eqref{eq:sol} gives the background \eqref{eq:u0}, which is a trivial solution. If $A$ is replaced by $gA$ with $g\in GL(N,\Real)$, then $G_N$ and $H_N$ are both multiplied by $\det g$. Hence the solution depends only on the point $[A]\in\Gr(N,M)$, as in the KP case. The factor $e^{\gamma x^2/2}$ in $\tau_{bg}$ cancels in \eqref{eq:sol}. It is needed only for \eqref{eq:bil}.
	
	\subsection{The Pl\"ucker expansion of \texorpdfstring{$\tau_\pm$}{tau+-}}
	For an $N$-element subset $I=\{i_1<\cdots<i_N\}$ of $[M]=\{1,\dots,M\}$, let $\Delta_I(A)$ be the maximal minor of $A$ formed by the columns in $I$. These are the Pl\"ucker coordinates of $[A]\in\Gr(N,M)$. Let $\Sc(A)$ be the set of those $I$ with $\Delta_I(A)\ne0$. By the Binet--Cauchy formula (as for KP solitons \cite{Ko17}),
	\[
	G_N=\sum_{I\in\Sc(A)}\Delta_I(A)\,\Wr(\Psi_{a_{i_1}},\dots,\Psi_{a_{i_N}}),\qquad H_N=\sum_{I\in\Sc(A)}\Delta_I(A)\,\Wr(\Psi_{a_{i_1}},\dots,\Psi_{a_{i_N}},\rho).
	\]
	For $I\in\Sc(A)$, we put $a_I=\sum_{i\in I}a_i$, $\ka_I=\sum_{i\in I}\ka(a_i)$, $\beta_I=\sum_{i\in I}\beta(a_i)$, $\xi_I=\sum_{i\in I}\xi(a_i)$,
	\begin{equation}\label{eq:EI}
		E_I=\Gamma_I\,e^{\xi_I}\,\Theta(x+a_I),\quad E^*_I=\Gamma_I\,e^{\xi_I}\,\Theta(x+a_I+a_*),\quad \Gamma_I=\prod_{i\in I}\Gamma(a_i)\prod_{i<j\in I}B(a_i,a_j),
	\end{equation}
	and
	\begin{equation}\label{eq:rI}
		r_I=\#\{i\in I:\ a_i>a_*\},\qquad C_I=\prod_{i\in I}c_i,\qquad c_i=|B(a_i,a_*)|.
	\end{equation}
	Note that $\Gamma_I>0$, $E_I>0$ and $E^*_I>0$, and that $c_i=0$ if and only if $a_i=a_*$. Let $\Sc_*(A)=\{I\in\Sc(A):\ C_I\ne0\}$. If no $a_j$ equals $a_*$, then $\Sc_*(A)=\Sc(A)$.
	
	\begin{proposition}[Pl\"ucker expansion]\label{prop:pluecker}
		The $\tau$-functions \eqref{eq:taupm} are given by
		\begin{equation}\label{eq:pluecker}
			\tau_-=e^{\gamma x^2/2}\sum_{I\in\Sc(A)}\Delta_I(A)\,E_I,\qquad \tau_+=\Gamma(a_*)\,e^{\gamma x^2/2+\xi(a_*)}\sum_{I\in\Sc_*(A)}(-1)^{r_I}\,\Delta_I(A)\,C_I\,E^*_I .
		\end{equation}
	\end{proposition}
	\begin{proof}
		By Lemma \ref{lem:wr} (cf.\ \cite[(3.13)]{LZ22}), 
		\[
		\Wr(\Psi_{a_{i_1}},\dots,\Psi_{a_{i_N}})=\frac{E_I}{\Theta(x)},\quad \text{and}\quad \tau_{bg}\frac{E_I}{\Theta(x)}=e^{\gamma x^2/2}E_I.
		\]		
		For $H_N$, if $a_*\notin\{a_i\}_{i\in I}$, we apply Lemma \ref{lem:wr} to the points $a_{i_1},\dots,a_{i_N},a_*$ in this order. This gives the extra factor $\Gamma(a_*)e^{\xi(a_*)}\prod_{i\in I}B(a_i,a_*)$ and the shift $a_I\to a_I+a_*$ in $\Theta$. By Lemma \ref{lem:two}, $B(a_i,a_*)$ has the sign of $a_*-a_i$, so that $\prod_{i\in I}B(a_i,a_*)=(-1)^{r_I}C_I$. If $a_i=a_*$ for some $i\in I$, the Wronskian has two equal columns and vanishes.
	\end{proof}
	
	The formula \eqref{eq:pluecker} is the analogue of the expansion $\tau=\sum_I\Delta_I(A)E_I$ for KP solitons \cite{Ko17}. The sign of the $I$-th term of $\tau_+$ is $(-1)^{r_I}\sgn\Delta_I(A)$, where $r_I$ is the number of points $a_i$, $i\in I$, to the right of $a_*$. On a constant background, $(-1)^{r_I}C_I$ is replaced by $\prod_{i\in I}(\ka_*-\ka_i)$.
	
	\subsection{Regularity of the mKP solutions}
	We now discuss the regularity of the solution \eqref{eq:sol}. The main point is that neither $\tau_-$ nor $\tau_+$ may vanish. If $[A]\in\Gr(N,M)_{\ge0}$, then all the terms of $\tau_-$ in \eqref{eq:pluecker} have the same sign, as for KP solitons. The terms of $\tau_+$, however, carry the additional signs $(-1)^{r_I}$, so that total nonnegativity alone is not enough. The following theorem shows that the solution is regular if $r_I$ is the same for all these terms. It also writes $u$ in terms of weighted averages, which we use in Section \ref{sec:dom} to describe the shape of the solution.
	\begin{theorem}\label{thm:reg}
		Assume that $[A]\in\Gr(N,M)_{\ge0}$, that $\Sc_*(A)$ is not empty, and that $r_I$ takes the same value $r$ for all $I\in\Sc_*(A)$. Then, for a representative $A$ with $\Delta_I(A)\ge0$ for all $I$, we have $\tau_->0$ and $(-1)^r\tau_+>0$ on $\Real^3$, and the solution \eqref{eq:sol} is regular. Moreover,
		\begin{equation}\label{eq:avg}
			u=\ka_*+\sum_{I\in\Sc_*(A)}p^*_I\big(\ka_I+\Lambda(x+a_I+a_*)\big)-\sum_{I\in\Sc(A)}p_I\big(\ka_I+\Lambda(x+a_I)\big),
		\end{equation}
		where
		\[
		p_I=\frac{\Delta_IE_I}{\sum_{J\in\Sc(A)}\Delta_JE_J}\quad(I\in\Sc(A)),\qquad
		p^*_I=\frac{\Delta_IC_IE^*_I}{\sum_{J\in\Sc_*(A)}\Delta_JC_JE^*_J}\quad(I\in\Sc_*(A))
		\]
		are positive weights with $\sum_{I\in\Sc(A)}p_I=\sum_{I\in\Sc_*(A)}p^*_I=1$. Here $\Delta_I=\Delta_I(A)$; the weights do not depend on the choice of the representative $A$.
	\end{theorem}
	\begin{proof}
		Choose a representative $A$ with $\Delta_I\ge0$ for all $I$, so that $\Delta_I>0$ for $I\in\Sc(A)$. Since $E_I,E^*_I>0$, and $C_I>0$ for $I\in\Sc_*(A)$, all the terms of $\tau_-$ and of $(-1)^r\tau_+$ in \eqref{eq:pluecker} are positive. Both sums are nonempty, since $\emptyset\ne\Sc_*(A)\subseteq\Sc(A)$. Hence $\tau_->0$ and $(-1)^r\tau_+>0$ on $\Real^3$. By Theorem \ref{thm:main}, \eqref{eq:sol} then defines a solution of \eqref{eq:mKP} on all of $\Real^3$, and this solution is real-analytic, since $\tau_\pm$ are real-analytic and do not vanish.
		
		In the ratio $\tau_+/\tau_-$ the factor $e^{\gamma x^2/2}$ cancels, and the constants $\Gamma(a_*)$ and $(-1)^r$ disappear after taking logarithmic derivatives, while $e^{\xi(a_*)}$ contributes $\partial_x\xi(a_*)=\ka_*$. Hence, by \eqref{eq:pluecker},
		\[
		u=\ka_*+\partial_x\log\sum_{I\in\Sc_*(A)}\Delta_IC_IE^*_I-\partial_x\log\sum_{I\in\Sc(A)}\Delta_IE_I.
		\]
		Since $\Delta_I$ and $\Delta_IC_I$ do not depend on $(x,y,t)$, we have
		\[
		\partial_x\log\sum_{I\in\Sc(A)}\Delta_IE_I
		=\frac{\sum_{I\in\Sc(A)}\Delta_I\,\partial_xE_I}{\sum_{J\in\Sc(A)}\Delta_JE_J}
		=\sum_{I\in\Sc(A)}p_I\,\partial_x\log E_I,
		\]
		and in the same way
		\[
		\partial_x\log\sum_{I\in\Sc_*(A)}\Delta_IC_IE^*_I=\sum_{I\in\Sc_*(A)}p^*_I\,\partial_x\log E^*_I .
		\]
		Together with
		\[
		\partial_x\log E_I=\ka_I+\Lambda(x+a_I),\qquad
		\partial_x\log E^*_I=\ka_I+\Lambda(x+a_I+a_*),
		\]
		this yields \eqref{eq:avg}. The weights $p_I$ and $p^*_I$ are positive and sum to $1$ by construction. They are unchanged under $A\mapsto gA$, since all $\Delta_I$ are multiplied by $\det g$.
		
		Finally, $\Lambda$ is continuous and $L$-periodic, hence bounded, and $\Sc(A)$ is finite. Since $\Sc_*(A)\subseteq\Sc(A)$, each sum in \eqref{eq:avg} is a convex combination of the quantities $\ka_I+\Lambda(\cdot)$ with $I\in\Sc(A)$. Therefore, on $\Real^3$,
		\[
		|u|\le|\ka_*|+2\Big(\max_{I\in\Sc(A)}|\ka_I|+\max_{s\in[0,L]}|\Lambda(s)|\Big).
		\]
		Thus the solution is bounded.
	\end{proof}
	The condition on $r_I$ is easy to check in the following two cases. In (i), all the $a_j$ lie on one side of $a_*$, and the condition holds automatically. In (ii), $a_*$ lies between them, and $A$ splits into two blocks, one for the points on each side of $a_*$.
	\begin{corollary}\label{cor:smooth}
		(i) If $a_j\le a_*$ for all $j$, or $a_j\ge a_*$ for all $j$, then every $[A]\in\Gr(N,M)_{\ge0}$ with $\Sc_*(A)\ne\emptyset$ gives a regular solution. 
		
		(ii) If $a_1<\cdots<a_m<a_*<a_{m+1}<\cdots<a_M$ and $A=\mathrm{diag}(A^{\mathsf L},A^{\mathsf R})$ for some $0\le r\le N$, with $[A^{\mathsf L}]\in\Gr(N-r,m)_{\ge0}$ and $[A^{\mathsf R}]\in\Gr(r,M-m)_{\ge0}$, then the solution is regular.
	\end{corollary}
	\begin{proof}
		(i) If $a_j\le a_*$ for all $j$, then no $I$ contains an index $i$ with $a_i>a_*$, so that $r_I=0$ for all $I$. If $a_j\ge a_*$ for all $j$, then every $I\in\Sc_*(A)$ avoids the index of $a_*$ (if there is one), since $C_I=0$ otherwise. Hence all the elements of $I$ lie strictly to the right of $a_*$, and $r_I=N$. In both cases, Theorem \ref{thm:reg} applies: $\tau_+>0$ in the first case and $(-1)^N\tau_+>0$ in the second.
		
		(ii) $a_*$ is not among the $a_j$, so that $\Sc_*(A)=\Sc(A)\ne\emptyset$. Labeling the columns of $A^{\mathsf R}$ by $m+1,\dots,M$, we see that the only nonzero maximal minors of $A$ are $\Delta_{I\cup J}(A)=\Delta_I(A^{\mathsf L})\Delta_J(A^{\mathsf R})$ with $I\subset\{1,\dots,m\}$, $|I|=N-r$, and $J\subset\{m+1,\dots,M\}$, $|J|=r$. Hence $[A]\in\Gr(N,M)_{\ge0}$, and every $I\in\Sc(A)$ has exactly $r$ elements to the right of $a_*$.
	\end{proof}
	The next example is case (ii) of Corollary \ref{cor:smooth} on a constant background.
	\begin{example}[Bright and dark line-solitons on a constant background]\label{ex:bd}
		On a constant background, $v_0=0$ and $\tau_{bg}=1$ (cf.\ Remark \ref{rem:vdm} and \cite{Ch17,Ch18,LL26}). Then $\Psi_a$ is replaced by $e^{\xi(\ka)}$ with $\xi(\ka)=\ka x+\ka^2y-4\ka^3t$, and the background is the constant $u=\ka_*$. Let
		\[
		\ka_1<\ka_2<\ka_*<\ka_3<\ka_4,\qquad A=\begin{pmatrix}d_1&d_2&0&0\\0&0&d_3&d_4\end{pmatrix},\quad d_1,d_2,d_3,d_4>0.
		\]
		Then $A=\mathrm{diag}(A^{\mathsf L},A^{\mathsf R})$ with $m=2$ and $r=1$, and the nonzero Pl\"ucker coordinates are $\Delta_{ij}=d_id_j$ with $i\in\{1,2\}$, $j\in\{3,4\}$. With $\xi_j=\xi(\ka_j)$, we have
		\[
		\tau_-=\sum_{i=1,2}\,\sum_{j=3,4}\Delta_{ij}\,(\ka_j-\ka_i)\,e^{\xi_i+\xi_j},
		\]
		and $\tau_+$ is obtained by multiplying the $(i,j)$-term by $(\ka_*-\ka_i)(\ka_*-\ka_j)\,e^{\xi(\ka_*)}$, which is negative. Hence $\tau_->0>\tau_+$, and the solution is regular.

		There are four dominant regions $ij$ ($e^{\xi_{i}+\xi_{j}}$), labeled $13$, $14$, $23$ and $24$, and $u\to\ka_*$ in each of them. The boundaries $13|23$ and $14|24$ form the $[1,2]$-soliton, and the boundaries $13|14$ and $23|24$ form the $[3,4]$-soliton. This is an O-type configuration \cite{Ko17}.

		Near the $[i,j]$-soliton only two terms of $\tau_\pm$ matter. Up to constants and a common exponential factor, they are $1+e^{\eta}$ in $\tau_-$ and $e^{\xi(\ka_*)}(1+e^{\eta+\delta})$ in $\tau_+$, where
		\[
		\eta=\xi_j-\xi_i+\eta_0,\qquad e^{\delta}=\frac{\ka_j-\ka_*}{\ka_i-\ka_*},
		\]
		and $\eta_0$ is a constant fixed by $A$. For instance, for the $[1,2]$-soliton between $13$ and $23$, $\eta_0=\log\frac{d_2(\ka_3-\ka_2)}{d_1(\ka_3-\ka_1)}$; between $14$ and $24$, $\ka_3$ is replaced by $\ka_4$. For $[i,j]=[1,2]$ and $[3,4]$, the numbers $\ka_i-\ka_*$ and $\ka_j-\ka_*$ have the same sign. So $\delta$ is real, and
		\begin{equation}\label{eq:bdprofile}
			u-\ka_*=\partial_x\log\frac{1+e^{\eta+\delta}}{1+e^{\eta}}=\frac{\ka_j-\ka_i}{2}\Big(\tanh\frac{\eta+\delta}{2}-\tanh\frac{\eta}{2}\Big).
		\end{equation}

		By \eqref{eq:bdprofile}, $u-\ka_*$ has the sign of $\delta$. For $[1,2]$, $\delta=\log\frac{\ka_*-\ka_2}{\ka_*-\ka_1}<0$, and the soliton is dark. For $[3,4]$, $\delta=\log\frac{\ka_4-\ka_*}{\ka_3-\ka_*}>0$, and the soliton is bright. The extremum is attained at $\eta=-\delta/2$, and its value
		\[
		\pm(\ka_j-\ka_i)\tanh\frac{|\delta|}{4}=\pm\Big(\sqrt{|\ka_j-\ka_*|}-\sqrt{|\ka_i-\ka_*|}\Big)^2
		\]
		does not depend on $A$. The $[i,j]$-soliton lies along $x+(\ka_i+\ka_j)y-4(\ka_i^2+\ka_i\ka_j+\ka_j^2)t=\mathrm{const}$. Across the intersection, its phase constant $\eta_0$ is shifted by
		\[
		\log\frac{(\ka_3-\ka_1)(\ka_4-\ka_2)}{(\ka_4-\ka_1)(\ka_3-\ka_2)}>0,
		\]
		as for the O-type KP soliton \cite{Ko17}. The KP solution $v=-2\partial_x^2\log\tau_-$ does not depend on $\ka_*$; only the polarity of the mKP solitons does. Both solitons are bright for $\ka_*<\ka_1$, and both are dark for $\ka_*>\ka_4$. For $\ka_*\in(\ka_1,\ka_2)\cup(\ka_3,\ka_4)$, the numbers $\ka_*-\ka_i$ and $\ka_*-\ka_j$ have opposite signs for $[i,j]=[1,2]$ or $[3,4]$. Then the two-term part $(\ka_*-\ka_i)+(\ka_*-\ka_j)e^{\eta}$ of $\tau_+$ vanishes on the line $e^{\eta}=(\ka_*-\ka_i)/(\ka_j-\ka_*)$, and the solution is singular, as in Proposition \ref{prop:sharp}.

		Figure \ref{fig:bd} shows the case $(\ka_1,\ka_2,\ka_3,\ka_4)=(-2,-1,\frac12,1)$, $\ka_*=0$ and $d_1=d_2=d_3=d_4=1$. The dark soliton has the minimum $-(\sqrt2-1)^2$, the bright one has the maximum $(1-1/\sqrt2)^2$, and the phase shift is $\log\frac{10}{9}$.
		\begin{figure}[htbp]
			\centering
			\includegraphics[width=0.5\textwidth]{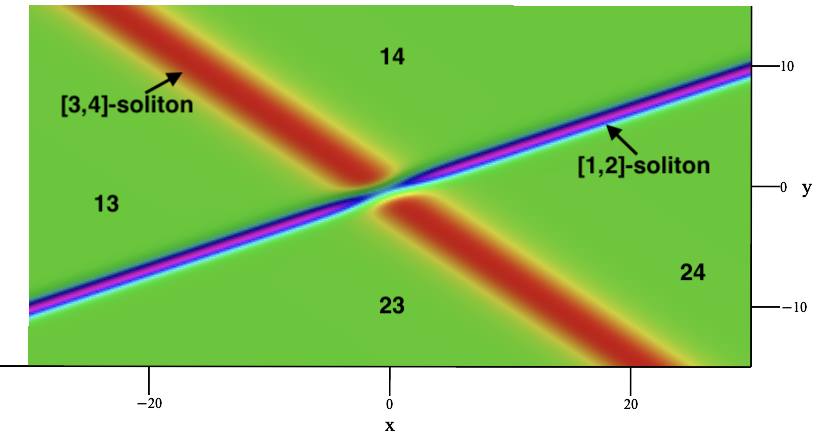}
			\caption{The solution $u(x,y,0)$ of Example~\ref{ex:bd}. The labels $13$, $14$, $23$, $24$ mark the dominant term $e^{\xi_i+\xi_j}$ in each region, where $u\approx0$. The $[1,2]$-soliton is dark and the $[3,4]$-soliton is bright.}
			\label{fig:bd}
		\end{figure}
	\end{example}

	For $N=1$, the condition of Theorem \ref{thm:reg} is also necessary.
	
\begin{figure}[htbp]
		\centering
		\includegraphics[width=10cm]{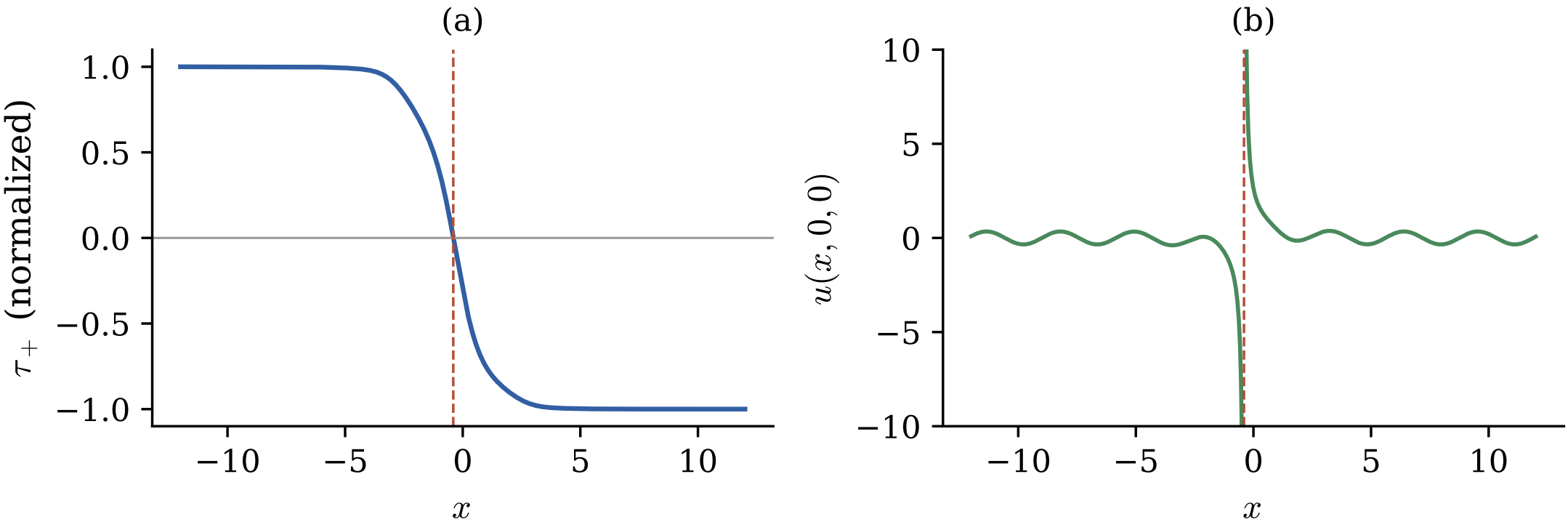}
		\caption{Illustration of the necessity part of Proposition~\ref{prop:sharp}, for the square lattice $L=\pi$, $q=e^{-\pi}$, with $a_*=-L/2$, $a_1=-2.0$, $a_2=-0.9$ (so that $\ka_1\approx-0.463<\ka_*=0<\ka_2\approx0.801$), $A=(1,1)$ and $y=t=0$. (a) $\tau_+(x,0,0)$, normalized by the sum of the absolute values of its two terms, tends to $+1$ as $x\to-\infty$ and to $-1$ as $x\to+\infty$, and vanishes at $x_0\approx-0.40$. (b) $u(x,0,0)$ has a pole at $x_0$.}
		\label{fig:singular}
	\end{figure}

	\begin{proposition}\label{prop:sharp}
		Let $M\ge2$ and $[A]\in\Gr(1,M)_{>0}$, i.e.\ $A=(\Delta_1,\dots,\Delta_M)$ with $\Delta_j>0$ for all $j$. Then the solution \eqref{eq:sol} is regular if and only if $a_*\notin(a_1,a_M)$.
	\end{proposition}
	\begin{proof}
		If $a_*\le a_1$ or $a_*\ge a_M$, the solution is regular by Corollary~\ref{cor:smooth}(i). Note that $\Sc_*(A)\ne\emptyset$: the $a_j$ are distinct, so at most one of them equals $a_*$, and $M\ge2$.
		
		Conversely, suppose that $a_1<a_*<a_M$. Then $r_{\{1\}}=0$, $r_{\{M\}}=1$ and $c_1,c_M>0$. On the line $y=t=0$, \eqref{eq:pluecker} gives
		\[
		\tau_+(x,0,0)=\Gamma(a_*)\,e^{\gamma x^2/2+\ka_*x}\sum_{j=1}^{M}(-1)^{r_{\{j\}}}\,b_j\,e^{\ka_jx}\,\Theta(x+a_j+a_*),
		\]
		where $b_j=\Delta_j\,c_j\,\Gamma(a_j)\ge0$ and $b_1,b_M>0$. Since $\Theta$ is bounded between two positive constants, the ratio of the $j$-th term to the first one is $O(e^{(\ka_j-\ka_1)x})$, and its ratio to the last one is $O(e^{(\ka_j-\ka_M)x})$. Because $\ka_1<\ka_j<\ka_M$ for $1<j<M$ (Lemma~\ref{lem:kbO}(a)), the first term, which is positive, dominates the sum as $x\to-\infty$, and the last term, which is negative, dominates it as $x\to+\infty$. Hence $\tau_+(x,0,0)>0$ for $x\ll0$ and $\tau_+(x,0,0)<0$ for $x\gg0$, so $\tau_+(\cdot,0,0)$ has a zero $x_0$, whereas $\tau_->0$ since all the $\Delta_j$ are positive. Since $\tau_+(x,0,0)$ is real-analytic and not identically zero, $x_0$ is a zero of some finite order $k\ge1$, and
		\[
		u(x,0,0)=\partial_x\log|\tau_+(x,0,0)|-\partial_x\log\tau_-(x,0,0)=\frac{k}{x-x_0}+O(1),\quad \text{for} \quad x\to x_0 .
		\]
		Thus $u$ has a pole at $(x_0,0,0)$ (see Fig.~\ref{fig:singular}), and the solution is not regular.
	\end{proof}
	
	By Proposition~\ref{prop:sharp}, the regular solutions in $\Gr(1,M)_{>0}$ are completely characterized. For general $N$, we do not attempt such a characterization. The following remark says what changes for $N\ge2$, and comments on the KP solutions and on the limit $q\to0$.
	\begin{remark}\label{rem:reg}
		(a) For $N\ge2$, if $r_I$ takes more than one value on $\Sc_*(A)$, the terms of $\tau_+$ have different signs, and $\tau_+$ may vanish. A necessary and sufficient condition for regularity in this case is left for future work (see Proposition \ref{prop:O} for an O-type family).\\
		(b) The KP solution $v=v_0-2\partial_x^2\log G_N$, i.e.\ the KP soliton on the Lam\'e background \cite{LZ22,Ka23,LSZ25}, is regular for every $[A]\in\Gr(N,M)_{\ge0}$, since $\tau_->0$.\\
		(c) As $q\to0$, \eqref{eq:pluecker} becomes the expansion of the mKP solitons on a constant background \cite{Ch17,Ch18,LL26}.
	\end{remark}
	
	\subsection{Dominant regions and soliton graphs}\label{sec:dom}
	As for KP solitons \cite{CK09,KW14,Ko17}, the shape of a solution is read off from the dominant exponentials of $\tau_\pm$. Throughout this subsection we assume the conditions of Theorem \ref{thm:reg}, and we choose $A$ with $\Delta_I(A)>0$ for all $I\in\Sc(A)$.

	For $I\in\Sc(A)$ and $J\in\Sc_*(A)$, we put
	\[
	\ell_I=\xi_I+\log\big(\Delta_I(A)\Gamma_I\big),\qquad \ell^*_J=\ell_J+\log C_J .
	\]
	These are affine functions of $(x,y,t)$. By \eqref{eq:pluecker},
	\begin{equation}\label{eq:tauell}
		\tau_-=e^{\gamma x^2/2}\sum_{I\in\Sc(A)}e^{\ell_I}\,\Theta(x+a_I),\qquad (-1)^r\tau_+=\Gamma(a_*)\,e^{\gamma x^2/2+\xi(a_*)}\sum_{J\in\Sc_*(A)}e^{\ell^*_J}\,\Theta(x+a_J+a_*).
	\end{equation}
	All terms are positive. The factors $\Theta(\cdot)$ are periodic and bounded between two positive constants. So, as for KP solitons, the size of each term is decided by its phase.

	\begin{definition}\label{def:dom}
		Fix time $t$.\\
		(a) The \emph{dominant region} of $I\in\Sc(A)$ for $\tau_-$ is
		\[
		\Dc_I=\big\{(x,y)\in\Real^2:\ \ell_I\ge\ell_{I'}\ \text{for all } I'\in\Sc(A)\big\}.
		\]
		The dominant region $\Dc^*_J$ of $J\in\Sc_*(A)$ for $\tau_+$ is defined in the same way with $\ell^*$.\\
		(b) The \emph{contour plot} of $\tau_-$ is the union of the boundaries of the $\Dc_I$, i.e.\ the set where $\max_I\ell_I$ is attained at least twice. Each edge of it separates two regions $\Dc_I$, $\Dc_J$. We label an edge with $I=I_0\cup\{i\}$, $J=I_0\cup\{j\}$, $i<j$, by $[i,j]$. The labeled contour plot is the \emph{soliton graph} of the solution.\\
		(c) For $R\ge0$ and nonempty $\mathcal J\subset\Sc(A)$, put
		\[
		\Dc_{\mathcal J}(R)=\big\{(x,y):\ \ell_I-\ell_{I'}\ge R\ \text{for all } I\in\mathcal J,\ I'\in\Sc(A)\setminus\mathcal J\big\},
		\]
		and define $\Dc^*_{\mathcal J^*}(R)$ for $\mathcal J^*\subset\Sc_*(A)$ in the same way with $\ell^*$. We write $\Dc_I(R)=\Dc_{\{I\}}(R)$ and $\Dc_{I,J}(R)=\Dc_{\{I,J\}}(R)$.
	\end{definition}

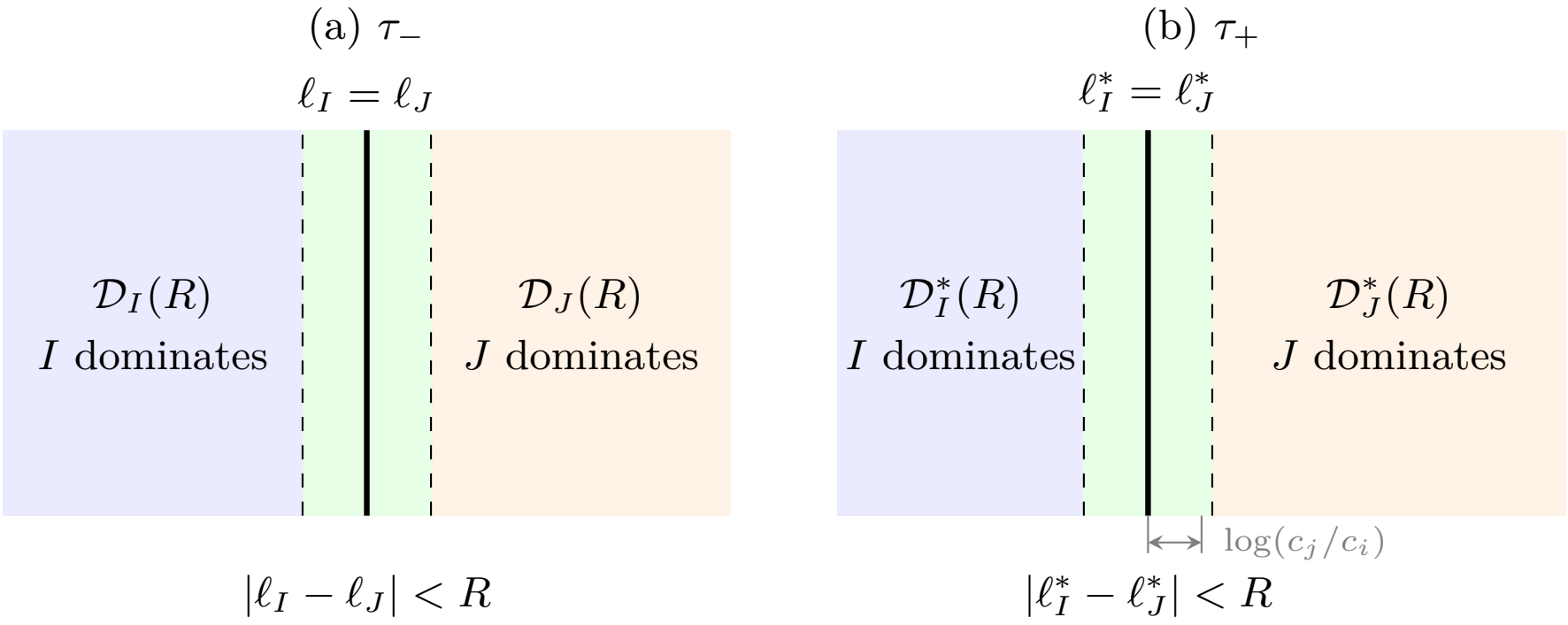
\begin{figure}[htbp]
		\centering
		\begin{tikzpicture}[scale=0.8]
			\begin{scope}
				\fill[blue!8] (-3.4,-1.8) rectangle (-0.6,1.8);
				\fill[orange!10] (0.6,-1.8) rectangle (3.4,1.8);
				\fill[green!10] (-0.6,-1.8) rectangle (0.6,1.8);
				\draw[dashed] (-0.6,-1.8)--(-0.6,1.8);
				\draw[dashed] (0.6,-1.8)--(0.6,1.8);
				\draw[very thick] (0,-1.8)--(0,1.8) node[above,font=\small]{$\ell_I=\ell_J$};
				\node[font=\small,align=center] at (-2.0,0) {$\Dc_I(R)$\\[2pt]$I$ dominates};
				\node[font=\small,align=center] at (2.0,0) {$\Dc_J(R)$\\[2pt]$J$ dominates};
				\node[font=\small] at (0,-2.55) {$|\ell_I-\ell_J|<R$};
				\node[font=\small] at (0,2.75) {(a) $\tau_-$};
			\end{scope}
			\begin{scope}[xshift=7.8cm]
				\fill[blue!8] (-3.4,-1.8) rectangle (-1.1,1.8);
				\fill[orange!10] (0.1,-1.8) rectangle (3.4,1.8);
				\fill[green!10] (-1.1,-1.8) rectangle (0.1,1.8);
				\draw[dashed] (-1.1,-1.8)--(-1.1,1.8);
				\draw[dashed] (0.1,-1.8)--(0.1,1.8);
				\draw[very thick] (-0.5,-1.8)--(-0.5,1.8) node[above,font=\small]{$\ell^*_I=\ell^*_J$};
				\node[font=\small,align=center] at (-2.25,0) {$\Dc^*_I(R)$\\[2pt]$I$ dominates};
				\node[font=\small,align=center] at (1.75,0) {$\Dc^*_J(R)$\\[2pt]$J$ dominates};
				\draw[gray] (0,-1.8)--(0,-2.15);
				\draw[gray] (-0.5,-1.8)--(-0.5,-2.15);
				\draw[gray,<->,>=stealth] (-0.5,-2.05)--(0,-2.05);
				\node[font=\scriptsize,gray,anchor=west] at (0.05,-2.05) {$\log(c_j/c_i)$};
				\node[font=\small] at (-0.5,-2.55) {$|\ell^*_I-\ell^*_J|<R$};
				\node[font=\small] at (0,2.75) {(b) $\tau_+$};
			\end{scope}
		\end{tikzpicture}
		\caption{One edge of the soliton graph, $I=I_0\cup\{i\}$ and $J=I_0\cup\{j\}$ in $\Sc_*(A)$; both panels show the same part of the $xy$-plane. (a) Regions of $\tau_-$. (b) Regions of $\tau_+$. Since $\ell^*_J-\ell^*_I=\ell_J-\ell_I+\log(c_j/c_i)$, the edge of $\tau_+$ is parallel to that of $\tau_-$ (gray tick) and moved by $\log(c_j/c_i)$; drawn for $c_j>c_i$. Deep in $\Dc_I$ and $\Dc_J$, $u$ is a translate of the background (Theorem~\ref{thm:dom}(a)). Across the two edges, $u$ is the $[i,j]$-soliton $u^{[i,j]}(x+a_{I_0},y,t)$, which connects $u_0^{[a_*]}(x+a_I)$ and $u_0^{[a_*]}(x+a_J)$ (Theorem~\ref{thm:dom}(b)).}
		\label{fig:interface}
	\end{figure}

	So $\Dc_I(R)$ is the part of $\Dc_I$ at phase distance $\ge R$ from every other region. $\Dc_{I,J}(R)$ is a strip around the edge $\ell_I=\ell_J$ that stays at distance $\ge R$ from all other regions (Fig.~\ref{fig:interface}). The contour plot depends only on the affine functions $\ell_I$. It is the same as for the KP soliton with the phases $\ka_jx+\beta_jy+\Omega_jt$ \cite{CK09,Ko17}. Since $\ell^*_J-\ell_J=\log C_J$ is constant, the regions $\Dc^*_J$ are the regions $\Dc_J$ with each edge moved parallel to itself (Fig.~\ref{fig:interface}(b)). The edge $\ell^*_I=\ell^*_J$ is $\ell_I=\ell_J$ moved by $\log(c_j/c_i)$ in the phase.

	Next, we describe $u$ itself. For $I\in\Sc(A)$ and $J\in\Sc_*(A)$, we define the $L$-periodic functions
	\begin{equation}\label{eq:uIJ}
		u_{I,J}(x)=\ka_*+\ka_J-\ka_I+\Lambda(x+a_J+a_*)-\Lambda(x+a_I).
	\end{equation}
	We have $u_{I,J}=\partial_x\log\big(e^{\xi(a_*)}E^*_J/E_I\big)$, so $u_{I,J}$ is the solution we would get if $\tau_-$ and $\tau_+$ had the single terms $I$ and $J$. Its mean is $\ka_*+\ka_J-\ka_I$. In particular, $u_{I,I}(x)=u_0^{[a_*]}(x+a_I)$ is a translate of the background.

	\begin{proposition}\label{prop:conv}
		With the weights $p_I$, $p^*_J$ of Theorem \ref{thm:reg},
		\begin{equation}\label{eq:conv}
			u=\sum_{I\in\Sc(A)}\,\sum_{J\in\Sc_*(A)}p_I\,p^*_J\,u_{I,J}(x).
		\end{equation}
		The weights are positive and $\sum_{I,J}p_Ip^*_J=1$. So $u$ is a convex combination of the periodic waves $u_{I,J}$.
	\end{proposition}
	\begin{proof}
		Insert $\sum_Ip_I=\sum_Jp^*_J=1$ into \eqref{eq:avg}: write $\ka_*=\sum_{I,J}p_Ip^*_J\ka_*$, $\sum_Jp^*_J(\ka_J+\Lambda(x+a_J+a_*))=\sum_{I,J}p_Ip^*_J(\ka_J+\Lambda(x+a_J+a_*))$, and similarly for the last sum. Then use \eqref{eq:uIJ}, e.g.,
		\begin{align*}
			u&=\ka_*+\sum_{J}p_{J}^*(\ka_{J}+\Lambda(x+a_{J}+a_{*}))-\sum_{I}p_{I}(\ka_I+\Lambda(x+a_{I}))\\
			&=\sum_{I,J}p_{I}p_{J}^{*}\ka_*+\sum_{I,J}p_{I}p_{J}^{*}(\ka_{J}+\Lambda(x+a_{J}+a_{*}))-\sum_{I,J}p_{I}p_{J}^{*}(\ka_I+\Lambda(x+a_{I}))\\
			&=\sum_{I,J}p_{I}p_{J}^{*}(\ka_*+\ka_{J}-\ka_I+\Lambda(x+a_{J}+a_{*})-\Lambda(x+a_{I}))=\sum_{I,J}p_{I}p_{J}^{*}u_{I,J}(x).
		\end{align*}
	\end{proof}
	The weights are the relative sizes of the terms of $\tau_\pm$. Hence $u\approx u_{I,J}$ wherever $p_I\approx1$ and $p^*_J\approx1$, and $u$ is a convex combination of a few waves $u_{I,J}$ wherever only a few weights are not small. This is how we read off the shape of a solution below. The next lemma says where a weight is small.

	\begin{lemma}\label{lem:weights}
		For $I,I'\in\Sc(A)$,
		\[
		\frac{p_{I'}}{p_I}=\dfrac{\Delta_{I'}E_{I'}}{\Delta_{I}E_{I}}=e^{\ell_{I'}-\ell_I}\,\frac{\Theta(x+a_{I'})}{\Theta(x+a_I)},
		\]
		and the last factor is bounded between two positive constants. The same holds for $p^*$ and $\ell^*$. Consequently, as $R\to\infty$:\\
		(a) For $\tau_-$, on $\Dc_{\mathcal J}(R)$, $\sum_{I'\notin\mathcal J}p_{I'}\to0$ uniformly;\\
		(b) For $\tau_+$, on $\Dc_{\mathcal J}(R)$, if $\mathcal J^*=\mathcal J\cap\Sc_*(A)\ne\emptyset$, then $\sum_{J'\notin\mathcal J^*}p^*_{J'}\to0$ uniformly.
	\end{lemma}
	\begin{proof}
		The ratio follows from the definitions in Theorem \ref{thm:reg} and $\Delta_I\Gamma_Ie^{\xi_I}=e^{\ell_I}$. 
		
		For (a), $p_{I'}\le p_{I'}/p_I$ ($p_{I}<1$) for any $I\in\mathcal J$, and $\ell_{I'}-\ell_I\le-R$ on $\Dc_{\mathcal J}(R)$. We have
		\[
		\sum_{I'\notin\mathcal J} p_{I'}\le \sum_{I'\notin\mathcal J} \dfrac{p_{I'}}{p_I} \le \#\Sc(A)\cdot\dfrac{\max \Theta}{\min \Theta}e^{-R}.
		\]
		As $R$ approaches infinity, the expression above approaches zero.
		
		For (b), $\ell^*_{J'}-\ell^*_J=\ell_{J'}-\ell_J+\log(C_{J'}/C_J)$, and the last term is one of finitely many constants.
	\end{proof}

	The edges of the $[i,j]$-soliton graph carry the following solutions.
	\begin{definition}\label{def:ij}
		Let $i<j$ be such that $a_i$ and $a_j$ do not lie on opposite sides of $a_*$, and let $\eta_0\in\Real$. Put $A=(\Gamma(a_i)^{-1},e^{\eta_0}\Gamma(a_j)^{-1})$, $\eta=\xi_j-\xi_i+\eta_0$ and
		\begin{equation}\label{eq:ij}
			u^{[i,j]}=\ka_*+\partial_x\log\frac{c_i\,\Theta(x+a_i+a_*)+c_j\,e^{\eta}\,\Theta(x+a_j+a_*)}{\Theta(x+a_i)+e^{\eta}\,\Theta(x+a_j)}, \qquad c_i=|B(a_i,a_*)|.
		\end{equation}
		We call $u^{[i,j]}$ the \emph{$[i,j]$-soliton}. It is a \emph{line-soliton} if $a_*\notin\{a_i,a_j\}$ and a \emph{kink} if $a_*\in\{a_i,a_j\}$.
	\end{definition}
	By Proposition \ref{prop:pluecker} with $N=1$, $M=2$, $u^{[1,2]}$ is the solution \eqref{eq:sol} for $a_1<a_2$ and $A=(\Gamma(a_1)^{-1},e^{\eta_0}\Gamma(a_2)^{-1})$. The theorem below tells us that the entire plane can be constructed by piecing together chosen dominant domains.
	\begin{theorem}\label{thm:dom}
		Assume the conditions of Theorem \ref{thm:reg}, and fix $t$. All limits are uniform as $R\to\infty$.\\
		(a) (Backgrounds) If $I\in\Sc_*(A)$, i.e.\ $\ka_i\ne\ka_*$ for all $i\in I$, then on $\Dc_I(R)$,
		\[
		u-u_0^{[a_*]}(x+a_I)\to0 .
		\]
		(b) (Line-solitons and kinks) Let $I=I_0\cup\{i\}$ and $J=I_0\cup\{j\}$ be in $\Sc(A)$ with $i<j$, and assume $\ka_k\ne\ka_*$ for $k\in I_0$. Then on $\Dc_{I,J}(R)$,
		\[
		u(x,y,t)-u^{[i,j]}(x+a_{I_0},y,t)\to0,
		\]
		where $\eta_0$ in \eqref{eq:ij} is chosen so that $\eta(x+a_{I_0},y,t)=\ell_J-\ell_I$.\\
		(c) (Other periodic waves) If $I\notin\Sc_*(A)$, i.e.\ $\ka_i=\ka_*$ for some $i\in I$, and $J\in\Sc_*(A)$, then on $\Dc_I(R)\cap\Dc^*_J(R)$,
		\[
		u-u_{I,J}(x)\to0 .
		\]
		If moreover $I=I_0\cup\{i\}$ with $a_i=a_*$ and $J=I_0\cup\{j\}$, then $u_{I,J}(x)=u_0^{[a_j]}(x+a_{I_0}+a_*)$.
	\end{theorem}
	\begin{proof}
		For nonempty $\mathcal J\subset\Sc(A)$ and $\mathcal J^*\subset\Sc_*(A)$, keep only the terms in $\mathcal J$ and $\mathcal J^*$ in \eqref{eq:tauell}:
		\begin{equation}\label{eq:trunc}
			u^{\mathcal J,\mathcal J^*}=\ka_*+\partial_x\log\frac{\sum_{J\in\mathcal J^*}e^{\ell^*_J}\,\Theta(x+a_J+a_*)}{\sum_{I\in\mathcal J}e^{\ell_I}\,\Theta(x+a_I)} .
		\end{equation}
		By Proposition \ref{prop:conv} applied to the kept terms, $u^{\mathcal J,\mathcal J^*}$ is the convex combination of the $u_{I,J}$, $(I,J)\in\mathcal J\times\mathcal J^*$, with the weights $p_Ip^*_J$ renormalized to sum $1$. The functions $u_{I,J}$ are finitely many and bounded. Hence $u-u^{\mathcal J,\mathcal J^*}\to0$ wherever the dropped weights $\sum_{I\notin\mathcal J}p_I$ and $\sum_{J\notin\mathcal J^*}p^*_J$ tend to $0$. By Lemma \ref{lem:weights}, this is the case on $\Dc_{\mathcal J}(R)$ with $\mathcal J^*=\mathcal J\cap\Sc_*(A)\ne\emptyset$. It remains to identify $u^{\mathcal J,\mathcal J^*}$.

		(a) Take $\mathcal J=\mathcal J^*=\{I\}$. Then $u^{\{I\},\{I\}}=u_{I,I}=u_0^{[a_*]}(x+a_I)$.

		(b) Take $\mathcal J=\{I,J\}$. Since $\ka_k\ne\ka_*$ for $k\in I_0$, at most one of $I,J$ is outside $\Sc_*(A)$, so $\mathcal J^*\ne\emptyset$. If $I\notin\Sc_*(A)$ then $c_i=0$, and similarly for $J$. If $I,J\in\Sc_*(A)$, then $r_I=r_J$, so $a_i$, $a_j$ are not on opposite sides of $a_*$. Since $C_I=C_{I_0}c_i$ and $C_J=C_{I_0}c_j$, dividing numerator and denominator in \eqref{eq:trunc} by $C_{I_0}e^{\ell_I}$ and $e^{\ell_I}$ gives
		\[
		u^{\mathcal J,\mathcal J^*}=\ka_*+\partial_x\log\frac{c_i\,\Theta(x+a_I+a_*)+c_j\,e^{\ell_J-\ell_I}\,\Theta(x+a_J+a_*)}{\Theta(x+a_I)+e^{\ell_J-\ell_I}\,\Theta(x+a_J)} .
		\]
		With $a_I=a_{I_0}+a_i$, $a_J=a_{I_0}+a_j$, this is $u^{[i,j]}(x+a_{I_0},y,t)$, where $\eta_0=\log\{\Delta_J\Gamma_J/(\Delta_I\Gamma_I)\}-(\ka_j-\ka_i)a_{I_0}$.

		(c) Take $\mathcal J=\{I\}$, $\mathcal J^*=\{J\}$, so $u^{\mathcal J,\mathcal J^*}=u_{I,J}$. On $\Dc_I(R)\cap\Dc^*_J(R)$, the dropped weights of $\tau_-$ and $\tau_+$ tend to $0$ by the ratio in Lemma \ref{lem:weights}. For the last claim, $\ka_J-\ka_I=\ka_j-\ka_*$, and \eqref{eq:uIJ} gives 
		\[
		u_{I,J}(x)=\ka_j+\Lambda(s+a_j)-\Lambda(s), \quad \text{with}\quad s=x+a_{I_0}+a_*. 
		\]
		This is $u_0^{[a_j]}(s)$ by \eqref{eq:Ma}.
	\end{proof}

	Thus each region $\Dc_I$ of the soliton graph carries the translate $u_0^{[a_*]}(x+a_I)$ of the background, unless $I$ contains the index of $a_*$, i.e., Theorem \ref{thm:dom}(c). The edge $[i,j]$ between $\Dc_I$ and $\Dc_J$ carries the $[i,j]$-soliton with the phase shift $a_{I_0}$, i.e.\ $u^{[i,j]}(x+a_{I_0},y,t)$. By \eqref{eq:ij}, a line-soliton $u^{[i,j]}$ tends to $u_0^{[a_*]}(x+a_i)$ as $\eta\to-\infty$ and to $u_0^{[a_*]}(x+a_j)$ as $\eta\to+\infty$. So the line-soliton on this edge connects $u_0^{[a_*]}(x+a_I)$ and $u_0^{[a_*]}(x+a_J)$, and shifts the phase of the background by $a_J-a_I=a_j-a_i$.

\begin{figure}[t]
		\centering
		\newcommand{\fgseg}[5]{\draw[#5,rounded corners=1pt] (#1,#3) rectangle (#2,{#3+0.45}); \node at ({(#1+#2)/2},{#3+0.225}) {#4};}
		\begin{tikzpicture}[x=0.95cm,y=1cm,font=\footnotesize,
			t1/.style={fill=blue!8,draw=blue!45!black},
			t2/.style={fill=teal!10,draw=teal!55!black},
			tb/.style={fill=gray!12,draw=gray!55},
			tp/.style={fill=orange!14,draw=orange!60!black}]
			\node[anchor=west] at (0,0) {(a) $\delta=O(1)$: line-soliton};
			\node at (0.6,-0.725) {$\tau_-$};
			\fgseg{1.3}{8.8}{-0.95}{term 1 dominates}{t1}\fgseg{8.8}{10.4}{-0.95}{both}{tb}\fgseg{10.4}{15}{-0.95}{term 2 dominates}{t2}
			\node at (0.6,-1.275) {$\tau_+$};
			\fgseg{1.3}{8.0}{-1.5}{term 1 dominates}{t1}\fgseg{8.0}{9.6}{-1.5}{both}{tb}\fgseg{9.6}{15}{-1.5}{term 2 dominates}{t2}
			\node at (0.6,-1.875) {$u$};
			\fgseg{1.3}{8.0}{-2.1}{$u_0^{[a_*]}(x+a_1)$}{t1}\fgseg{8.0}{10.4}{-2.1}{line-soliton}{tb}\fgseg{10.4}{15}{-2.1}{$u_0^{[a_*]}(x+a_2)$}{t2}
			\draw[->,gray] (1.3,-2.4) -- (15.3,-2.4) node[right,black] {$\eta$};
			\draw[gray] (8.8,-2.47) -- (8.8,-2.33) (9.6,-2.47) -- (9.6,-2.33);
			\node at (8.75,-2.7) {$-\delta$}; \node at (9.65,-2.7) {$0$};
			\node[anchor=west] at (0,-3.2) {(b) $\delta\gg1$, i.e.\ $0<\ka_1\ll1$: table-top soliton};
			\node at (0.6,-3.925) {$\tau_-$};
			\fgseg{1.3}{8.8}{-4.15}{term 1 dominates}{t1}\fgseg{8.8}{10.4}{-4.15}{both}{tb}\fgseg{10.4}{15}{-4.15}{term 2 dominates}{t2}
			\node at (0.6,-4.475) {$\tau_+$};
			\fgseg{1.3}{3.7}{-4.7}{term 1}{t1}\fgseg{3.7}{5.1}{-4.7}{both}{tb}\fgseg{5.1}{15}{-4.7}{term 2 dominates}{t2}
			\node at (0.6,-5.075) {$u$};
			\fgseg{1.3}{3.7}{-5.3}{$u_0^{[a_*]}(x+a_1)$}{t1}\fgseg{3.7}{5.1}{-5.3}{front}{tb}\fgseg{5.1}{8.8}{-5.3}{plateau: $u_{1,2}$}{tp}\fgseg{8.8}{10.4}{-5.3}{front}{tb}\fgseg{10.4}{15}{-5.3}{$u_0^{[a_*]}(x+a_2)$}{t2}
			\draw[->,gray] (1.3,-5.6) -- (15.3,-5.6) node[right,black] {$\eta$};
			\draw[gray] (4.4,-5.67) -- (4.4,-5.53) (9.6,-5.67) -- (9.6,-5.53);
			\node at (4.4,-5.9) {$-\delta$}; \node at (9.6,-5.9) {$0$};
			\node[anchor=west] at (0,-6.4) {(c) $\ka_1=0$, i.e.\ $c_1=0$ and $\delta=+\infty$: kink};
			\node at (0.6,-7.125) {$\tau_-$};
			\fgseg{1.3}{8.8}{-7.35}{term 1 dominates}{t1}\fgseg{8.8}{10.4}{-7.35}{both}{tb}\fgseg{10.4}{15}{-7.35}{term 2 dominates}{t2}
			\node at (0.6,-7.675) {$\tau_+$};
			\fgseg{1.3}{15}{-7.9}{only term 2}{t2}
			\node at (0.6,-8.275) {$u$};
			\fgseg{1.3}{8.8}{-8.5}{$u_0^{[a_2]}(x+a_*)$}{tp}\fgseg{8.8}{10.4}{-8.5}{kink}{tb}\fgseg{10.4}{15}{-8.5}{$u_0^{[a_*]}(x+a_2)$}{t2}
			\draw[->,gray] (1.3,-8.8) -- (15.3,-8.8) node[right,black] {$\eta$};
			\draw[gray] (9.6,-8.87) -- (9.6,-8.73);
			\node at (9.6,-9.1) {$0$};
		\end{tikzpicture}
		\caption{The $\Gr(1,2)$ solutions of Example \ref{ex:one} across the line $\eta=0$ (not to scale). The dominant term of $\tau_-$ changes near $\eta=0$, where $\sigma$ in \eqref{eq:sigma} goes from $0$ to $1$. That of $\tau_+$ changes near $\eta=-\delta$, where $\sigma^*$ does. `Both' marks these layers, of width $O(1)$ in $\eta$. The last row of each panel is the solution \eqref{eq:four}. (a) $\delta=O(1)$: the two layers overlap; a line-soliton. (b) $\delta\gg1$: a plateau of width $\delta$ between them carries the wave $u_{1,2}$ with mean $\ka_2-\ka_1$ (Proposition \ref{prop:table}). (c) $\ka_1=0$: the first term of $\tau_+$ is absent and $\sigma^*\equiv1$. The plateau becomes a half-plane carrying $u_0^{[a_2]}(x+a_*)$, with mean $\ka_2$; only the front at $\eta\approx0$ remains. This is the kink \eqref{eq:kink12}.}
		\label{fig:fronts}
	\end{figure}
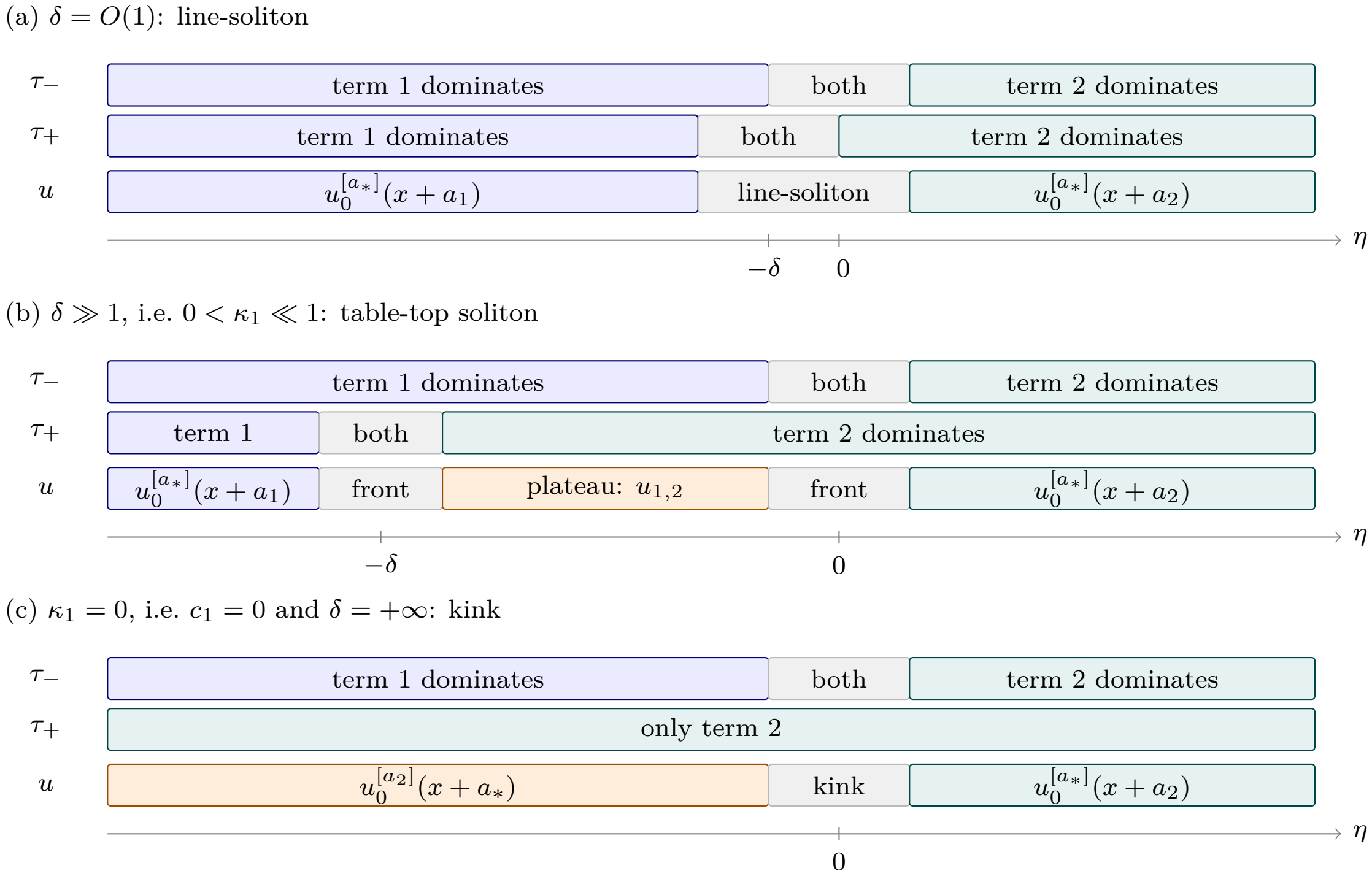

	\begin{example}[$\Gr(1,2)$, line-soliton]\label{ex:dom12}
		Let $a_1<a_2$, $A=(\Delta_1,\Delta_2)$ with $\Delta_1,\Delta_2>0$, and $a_*<a_1<a_2$ ($a_1<a_2<a_*$). Then $c_1,c_2>0$, $\Sc(A)=\Sc_*(A)=\{\{1\},\{2\}\}$ and $r_{\{1\}}=r_{\{2\}}$; Theorem \ref{thm:reg} applies. Write $\ell_j=\xi_j+\log(\Delta_j\Gamma(a_j))$ and
		\[
		\eta=\ell_2-\ell_1=\xi_2-\xi_1+\eta_0,\qquad \eta_0=\log\dfrac{\Delta_2\Gamma(a_2)}{\Delta_1\Gamma(a_1)}, \qquad \delta=\log\frac{c_2}{c_1}.
		\]
		Since $\ka_1<\ka_2$, $\eta$ is a nonconstant affine function of $(x,y)$, and $\ell^*_{\{2\}}-\ell^*_{\{1\}}=\eta+\delta$. The soliton graph has one edge, the line $\eta=0$:
		\[
		\Dc_{\{1\}}=\{\eta\le0\},\quad \Dc_{\{2\}}=\{\eta\ge0\},\quad \Dc^*_{\{1\}}=\{\eta\le-\delta\},\quad \Dc^*_{\{2\}}=\{\eta\ge-\delta\}.
		\]
		By Theorem \ref{thm:dom}(a), $u\to u_0^{[a_*]}(x+a_1)$ as $\eta\to-\infty$ and $u\to u_0^{[a_*]}(x+a_2)$ as $\eta\to+\infty$. In between, $u$ is the line-soliton; its exact profile is \eqref{eq:four} (Fig.~\ref{fig:fronts}(a)). The mixed wave $u_{\{1\},\{2\}}$, with mean $\ka_*+\ka_2-\ka_1$, would need $p_{\{1\}}\approx1$ and $p^*_{\{2\}}\approx1$, i.e.\ $\eta\ll0$ and $\eta+\delta\gg0$ (This needs $\delta$ large, Fig.~\ref{fig:fronts}(b)). It gives the table-top solitons of Section \ref{sec:table}.
	\end{example}

	For $N=1$, any two index sets differ in one element, e.g., $I_{0}={0}$. So every edge is an $[i,j]$-soliton, and we obtain the following.

	\begin{corollary}\label{cor:kink}
		Let $[A]\in\Gr(1,M)_{>0}$ and $a_1=a_*<a_2<\cdots<a_M$, i.e.\ $\ka_1=\ka_*$. Then the solution is regular. For $j\ge2$ and $R\to\infty$:\\
		(i) on $\Dc_{\{j\}}(R)$, $u-u_0^{[a_*]}(x+a_j)\to0$ (the background);\\
		(ii) on $\Dc_{\{1\}}(R)\cap\Dc^*_{\{j\}}(R)$, $u-u_0^{[a_j]}(x+a_1)\to0$ (another periodic wave);\\
		(iii) on $\Dc_{\{1\},\{j\}}(R)$, $u-u^{[1,j]}\to0$ with $\eta=\ell_{\{j\}}-\ell_{\{1\}}$ (the $[1,j]$-kink);\\
		(iv) on the line $y=t=0$, $u-u_0^{[a_2]}(x+a_1)\to0$ as $x\to-\infty$ and $u-u_0^{[a_*]}(x+a_M)\to0$ as $x\to+\infty$.\\
		The mean $\ka_j$ of $u_0^{[a_j]}$ differs from the mean $\ka_*$ of $u_0^{[a_*]}$. So the solution connects periodic waves with different means; we call it a \emph{kink}.
	\end{corollary}
	\begin{proof}
		Regularity is Proposition \ref{prop:sharp}. Items (i)--(iii) are Theorem \ref{thm:dom} with $I_0=\emptyset$. On $y=t=0$, $\ell_{\{j\}}-\ell_{\{k\}}=(\ka_j-\ka_k)x+\mathrm{const}$. So $(x,0,0)\in\Dc_{\{1\}}(R)\cap\Dc^*_{\{2\}}(R)$ for $x\le-x_R$ and $(x,0,0)\in\Dc_{\{M\}}(R)$ for $x\ge x_R$, for some $x_R$. This gives (iv).
	\end{proof}
	The same holds for $a_M=a_*$. By Proposition \ref{prop:sharp}, $a_*\in\{a_1,a_M\}$ is the boundary of the regular set in $\Gr(1,M)_{>0}$. Corollary \ref{cor:kink} says: the regular solutions on this boundary are exactly the kinks.

\begin{figure}[t]
		\centering
		\includegraphics[width=0.9\textwidth]{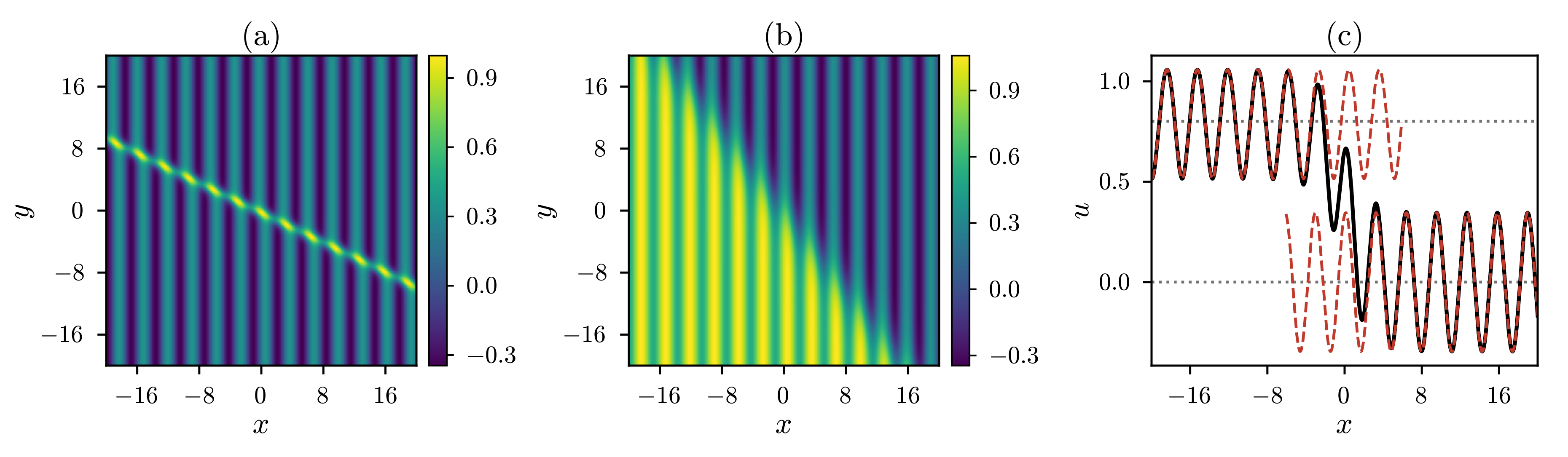}
		\caption{The $\Gr(1,2)$ solutions of Example \ref{ex:one} with $A=(1,1)$, square lattice, $t=0$; (a),(b) show $u(x,y,0)$. (a) Line-soliton, $(a_1,a_2)=(-1.3,-0.5)$, i.e.\ $(\ka_1,\ka_2)\approx(0.2815,1.8368)$. (b) The kink of Example \ref{ex:kink12}, $(a_1,a_2)=(-\pi/2,-0.9)$, i.e.\ $(\ka_1,\ka_2)\approx(0,0.8008)$. (c) The kink of (b) on $y=0$ (solid), with its limits $u_0^{[a_2]}(x+a_*)$ as $x\to-\infty$ and $u_0^{[a_*]}(x+a_2)$ as $x\to+\infty$ (dashed); dotted: the means $\ka_2$ and $0$.}
		\label{fig:gr12}
	\end{figure}

	\begin{example}[The $\Gr(1,2)$ kink]\label{ex:kink12}
		Let $M=2$, $a_1=a_*<a_2$, $A=(\Delta_1,\Delta_2)$ with $\Delta_1,\Delta_2>0$. Then $c_1=0$ and $\Sc_*(A)=\{\{2\}\}$. So $\tau_+$ has a single term, and $u=u^{[1,2]}$ exactly. Put $\eta=\ell_{\{2\}}-\ell_{\{1\}}$ and $P(x)=\Theta(x+a_2)/\Theta(x+a_*)$. By \eqref{eq:tauell}, up to a constant in $\tau_+$,
		\[
		\tau_-=e^{\gamma x^2/2+\ell_{\{1\}}}\,\Theta(x+a_*)\big(1+e^{\eta}P(x)\big),\qquad \tau_+=-\Gamma(a_{*})c_{2} e^{\gamma x^2/2+\xi(a_*)+\ell_{\{2\}}}\,\Theta(x+a_2+a_*).
		\]
		Taking logarithmic derivatives, with \eqref{eq:Ma} and $\partial_x\eta=\ka_2-\ka_*$, the solution is a convex combination of two periodic waves:
		\begin{equation}\label{eq:kink12}
			u=(1-\sigma)\,u_0^{[a_2]}(x+a_*)+\sigma\,u_0^{[a_*]}(x+a_2),\qquad \sigma=\frac{e^{\eta}P(x)}{1+e^{\eta}P(x)}=\frac12\Big(1+\tanh\frac{\eta+\log P(x)}{2}\Big).
		\end{equation}
		Since $P$ is periodic and positive, $\sigma\to0$ as $\eta\to-\infty$ and $\sigma\to1$ as $\eta\to+\infty$. The transition takes place along the curve $\eta+\log P(x)=0$, i.e.\ the line $\eta=0$ bent by a bounded periodic function. Across it, the mean of $u$ changes from $\ka_2$ to $\ka_*$. As $q\to0$, \eqref{eq:kink12} becomes the kink on a constant background \cite{Ch18}. For $a_*=-L/2$, the kink is shown in Fig.~\ref{fig:gr12}(b),(c) and Fig.~\ref{fig:fronts}(c). In Section \ref{sec:table}, it is obtained as the limit of table-top solitons.
	\end{example}

	\begin{remark}[Solutions independent of \texorpdfstring{$y$}{y}]\label{rem:mkdv}
		Suppose that $\beta_I$ is the same for all $I\in\Sc(A)$. Then $e^{\beta_Iy}$ cancels in \eqref{eq:sol}, and $u$ does not depend on $y$. Also $\partial_x^{-1}u_y\equiv\beta_*$, and $\tilde u(X,t)=u(X+6\beta_*t,t)$ satisfies the defocusing mKdV equation
		\begin{equation}\label{eq:mkdv}
			\tilde u_t-6\tilde u^2\tilde u_X+\tilde u_{XXX}=0
		\end{equation}
		on the periodic wave $u_0^{[a_*]}(X+6\beta_*t)$.
		By Lemma \ref{lem:kbO}(b), this happens if $a_{2N+1-k}=-L-a_k$ ($k=1,\dots,N$) and every $I\in\Sc(A)$ contains exactly one index of each pair. For example, if the $k$-th row of $A$ is $\mathbf e_k+(-1)^{N-k}\mathbf e_{2N+1-k}$, then $\Delta_I(A)\in\{0,1\}$. The solution is regular if all $a_j$ lie on one side of $a_*$ (Corollary \ref{cor:smooth}(i)). Since the pairs are symmetric about $-L/2$, this excludes the odd background $a_*=-L/2$. For $N=1$, the solution is a breather on the periodic wave, and for $a_*=a_1$ it is the kink of Example \ref{ex:kink12}. Breathers of the defocusing mKdV equation on elliptic waves were obtained in \cite{MP24,AP25,PW26,SF26} (see \cite{CP18} for the focusing case). We do not pursue this reduction here.
	\end{remark}

	\section{Examples of line-solitons and kinks}\label{sec:ex}
	Theorem \ref{thm:dom} describes a solution region by region and edge by edge, and we use it below without further comment. In this section, we study what it does not cover: how a line-soliton turns into a kink, what happens where kinks meet, and how two line-solitons cross.
	
	We fix the reference point $a_*=-L/2$, unless another position of $a_*$ is given. By Lemma \ref{lem:kbO}(b), $\ka_*=0$, so $a_j>a_*$ if and only if $\ka_j>0$. The background $u_0^{[a_*]}(x)=\Lambda(x-L/2)-\Lambda(x)$ is an odd function with mean zero, and the wave $u_{I,J}$ of \eqref{eq:uIJ} has mean $\ka_J-\ka_I$. We write $\beta_j=\beta(a_j)$ and $\Gamma_j=\Gamma(a_j)$. All figures are for the square lattice ($L=\pi$, $q=e^{-\pi}$; Appendix \ref{app:theta}) at $t=0$.
	
	\subsection{Table-top solitons}\label{sec:table}
	We first write the line-soliton of Example \ref{ex:dom12} and the kink of Example \ref{ex:kink12} in one formula.
	
	\begin{example}[$\Gr(1,2)$, $0\le\ka_1<\ka_2$]\label{ex:one}
		Let $A=(\Delta_1,\Delta_2)$, $\eta$ and $\delta=\log(c_2/c_1)$ be as in Example \ref{ex:dom12}, and put $P(s)=\Theta(s+a_2)/\Theta(s+a_1)$. By Lemma \ref{lem:weights},
		\[
		\dfrac{p_{\{2\}}}{p_{\{1\}}}=\dfrac{e^{\ell_2}\Theta(x+a_2)}{e^{\ell_1}\Theta(x+a_1)}=e^{\eta}P(x),\quad \dfrac{p^*_{\{2\}}}{p^*_{\{1\}}}=\dfrac{c_2}{c_1}\dfrac{e^{\ell_2}\Theta(x+a_{*}+a_2)}{e^{\ell_1}\Theta(x+a_{*}+a_1)}=e^{\eta+\delta}P(x+a_*).
		\]
		So the weights $\sigma=p_{\{2\}}$ and $\sigma^*=p^*_{\{2\}}$ are
		\begin{equation}\label{eq:sigma}
			\sigma=\frac12\Big(1+\tanh\frac{\eta+\log P(x)}{2}\Big),\qquad
			\sigma^*=\frac12\Big(1+\tanh\frac{\eta+\delta+\log P(x+a_*)}{2}\Big).
		\end{equation}
		For $\ka_1=0$, we have $c_1=0$ and $\sigma^*\equiv1$. By \eqref{eq:conv},
		\begin{equation}\label{eq:four}
			u=(1-\sigma)(1-\sigma^*)\,u_0^{[a_*]}(x+a_1)+\sigma\sigma^*\,u_0^{[a_*]}(x+a_2)+(1-\sigma)\sigma^*\,u_{1,2}(x)+\sigma(1-\sigma^*)\,u_{2,1}(x),
		\end{equation}
		where $u_{1,2}=u_{\{1\},\{2\}}$ and $u_{2,1}=u_{\{2\},\{1\}}$ have the means $\ka_2-\ka_1$ and $\ka_1-\ka_2$.
	\end{example}
	
	So $u$ has two fronts: the dominant term of $\tau_-$ changes at $\eta\approx0$, and that of $\tau_+$ at $\eta\approx-\delta$ (Fig.~\ref{fig:fronts}). If $\delta=O(1)$, the two fronts overlap, and we have an ordinary line-soliton. If $\delta\gg1$, then $(1-\sigma)\sigma^*\approx1$ for $-\delta\ll\eta\ll0$, and $u\approx u_{1,2}$ on a plateau between the fronts. We call this line-soliton a \emph{table-top soliton}. It occurs for small $\ka_1$. Indeed, taking the mean of \eqref{eq:two} with $(a,b)=(a_*,a_1)$, we obtain
	\begin{equation}\label{eq:width}
		\ka_1=c_1\,\mu(a_1),\qquad \mu(a_1)=\frac1L\int_0^L\frac{\Theta(s)\,\Theta(s+a_1+a_*)}{\Theta(s+a_*)\,\Theta(s+a_1)}\,ds>0 .
	\end{equation}
	
	\begin{proposition}\label{prop:table}
		Fix $a_2\in(a_*,0)$ and $\Delta_1,\Delta_2>0$, and let $u$ be the solution of Example \ref{ex:one} with $a_1\in[a_*,a_2)$.\\
		(a) For $a_1>a_*$, the plateau has the width $\delta=\log(1/\ka_1)+\log\big(c_2\,\mu(a_1)\big)$ in the phase $\eta$, and $c_2\,\mu(a_1)$ tends to $c_2\,\mu(a_*)>0$ as $a_1\to a_*$.\\
		(b) The $\tau$-functions \eqref{eq:tauell} of $u$ depend analytically on $a_1\in[a_*,a_2)$. At $a_1=a_*$, they are the $\tau$-functions of the kink in Example \ref{ex:kink12}, with the same $\Delta_1,\Delta_2$, and $u_{1,2}$ is the wave $u_0^{[a_2]}(x+a_*)$ on the side $\eta<0$ of the kink.
	\end{proposition}
	\begin{proof}
		(a) follows from \eqref{eq:width}, since $c_2$ does not depend on $a_1$, and $\mu$ is analytic in $a_1$ with $\mu(a_*)>0$. (b) The parameter $a_1$ enters \eqref{eq:tauell} only through $\ell_{\{1\}}$, $\Theta(x+a_1)$, $\Theta(x+a_1+a_*)$ and $c_1=B(a_*,a_1)$, which are analytic in $a_1$. At $a_1=a_*$, we have $c_1=0$, and $\tau_+$ keeps only its second term. The last claim is Theorem \ref{thm:dom}(c).
	\end{proof}
	
\begin{figure}[htbp]
		\centering
		\includegraphics[width=0.6\textwidth]{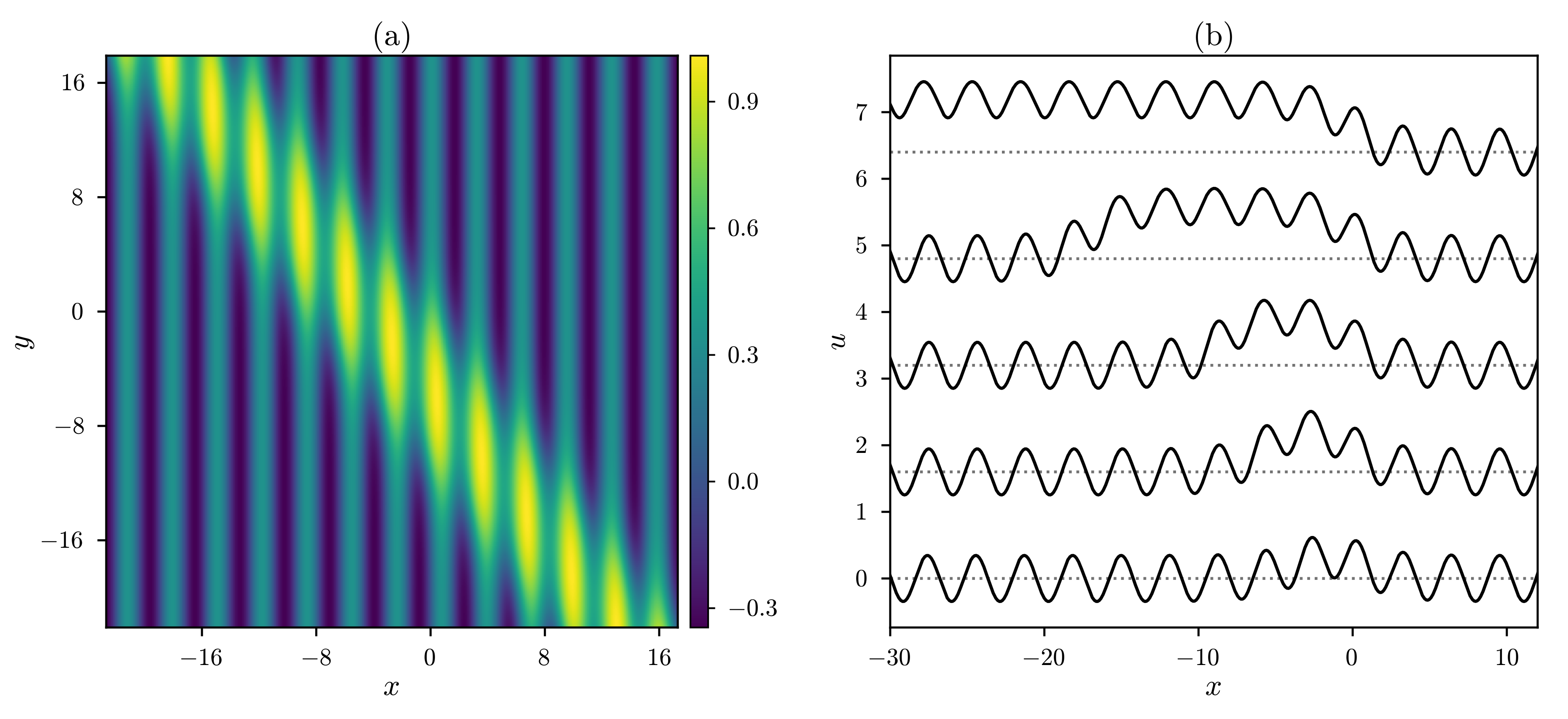}
		\caption{Table-top solitons as $\ka_1\to0^+$; $a_2=-0.9$ ($\ka_2\approx0.8008$), $A=(1,1)$, square lattice, $t=0$. (a) $u(x,y,0)$ of Example \ref{ex:one} with $\ka_1=10^{-3}$; $\delta\approx6.697$. (b) The solution on $y=0$ for $\ka_1=10^{-1},10^{-2},10^{-3},10^{-6}$ ($\delta\approx2.09,4.39,6.70,13.60$) and for the kink $\ka_1=0$, bottom to top; curves are shifted by $1.6$, and dotted lines mark the zero level of each.}
		\label{fig:table}
	\end{figure}

	As $\ka_1\to0^+$, the front $\eta\approx-\delta$ moves to infinity, and only the front $\eta\approx0$ remains (Fig.~\ref{fig:table}). The KP solution $v=-2\partial_x^2\log\tau_-$ sees only this front. At $\eta\approx-\delta$, $u$ passes between $u_0^{[a_*]}(x+a_1)$ and $u_{1,2}\approx u_0^{[a_2]}(x+a_*)$, whose Miura images $v_0(x+a_1)$ and $v_0(x+a_*)$ nearly coincide. Table-top solitons with logarithmically growing width are also known for the Gardner equation \cite{GPPS02,RO20}, which is related to mKdV with a nonvanishing boundary condition \cite{GFZ12}.
	
	For other $a_*$, the picture is the same. If $a_*<a_1$, replace $\ka_1$ by $\ka_1-\ka_*$ in \eqref{eq:width}. If $a_*>a_2$ and $a_2$ is close to $a_*$, then $\delta\ll-1$, and the plateau $0\ll\eta\ll-\delta$ carries the wave $u_{2,1}$ of \eqref{eq:four}, whose mean is below $\ka_*$. In a general soliton graph, the two fronts at an edge $[i,j]$ are $|\log(c_j/c_i)|$ apart in the phase (Fig.~\ref{fig:interface}), and $c_k$ is of the order $|\ka_k-\ka_*|$ by \eqref{eq:two}. So if $a_k$ is close to $a_*$, every edge $[i,j]$ with $k\in\{i,j\}$ carries a table-top soliton, with a plateau of width $\log(1/|\ka_k-\ka_*|)+O(1)$ (Figs.~\ref{fig:gr13}(b) and \ref{fig:gr23}(b)).
	
	\begin{remark}[Anti-kink]\label{rem:table}
		Follow the front $\eta\approx-\delta$ instead: replace $\Delta_2$ by $\Delta_2c_1/c_2$. Then $\tau_-$ and $\tau_+/c_1$ depend analytically on $a_1$, and at $a_1=a_*$ they give the \emph{anti-kink}
		\[
		u=\partial_x\log\big(\Delta_1\Gamma_1e^{\xi_1}\Theta(x+2a_*)+\Delta_2\Gamma_2e^{\xi_2}\Theta(x+a_2+a_*)\big)-\Lambda(x+a_*)
		\]
		from $u_0^{[a_*]}(x+a_*)$ to $u_0^{[a_2]}(x+a_*)$. So a table-top soliton is an anti-kink followed by a kink. The anti-kink is a regular solution: \eqref{eq:bil} is linear in $\tau_+$, so it holds for $(\tau_+/c_1,\tau_-)$ and hence at $a_1=a_*$, where both $\tau$-functions are, up to sign, sums of positive terms. Its KP solution is the translate $v_0(x+a_*)$ of the background, since $\tau_-$ has only one term at $a_1=a_*$.
	\end{remark}
	
	\subsection{Y-type solutions and junctions of kinks}\label{sec:graphs}\label{sec:gr23}
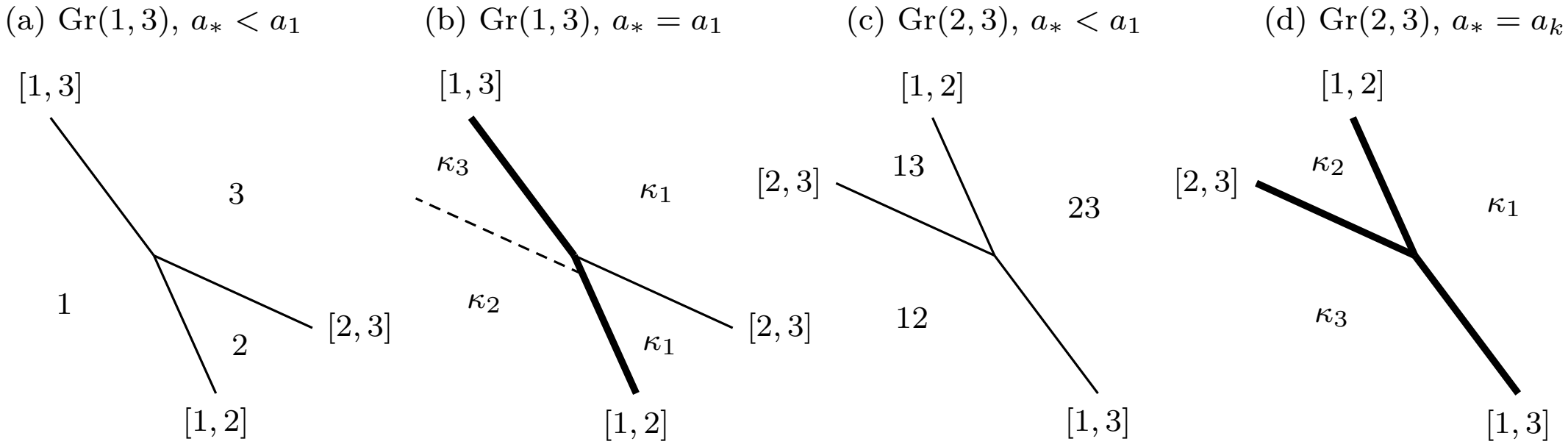
\begin{figure}[htbp]
		\centering
		\begin{tikzpicture}[scale=0.62,font=\footnotesize,
			sol/.style={semithick},kink/.style={line width=1.8pt},stp/.style={semithick,densely dashed}]
			\begin{scope}
				\node at (0,3.4) {(a) $\Gr(1,3)$, $a_*<a_1$};
				\draw[sol] (0,0)--(-1.5,2.0) node[above]{$[1,3]$};
				\draw[sol] (0,0)--(0.9,-2.0) node[below]{$[1,2]$};
				\draw[sol] (0,0)--(2.3,-1.05) node[right]{$[2,3]$};
				\node at (-1.3,-0.7) {$1$};
				\node at (1.2,0.9) {$3$};
				\node at (1.25,-1.3) {$2$};
			\end{scope}
			\begin{scope}[xshift=6.1cm]
				\node at (0,3.4) {(b) $\Gr(1,3)$, $a_*=a_1$};
				\draw[kink] (0,0)--(-1.5,2.0) node[above]{$[1,3]$};
				\draw[kink] (0,0)--(0.9,-2.0) node[below]{$[1,2]$};
				\draw[sol] (0,0)--(2.3,-1.05) node[right]{$[2,3]$};
				\draw[stp] (0.12,-0.27)--(-2.3,0.83);
				\node at (-1.3,-0.7) {$\ka_2$};
				\node at (-1.75,1.3) {$\ka_3$};
				\node at (1.2,0.9) {$\ka_1$};
				\node at (1.25,-1.3) {$\ka_1$};
			\end{scope}
			\begin{scope}[xshift=12.2cm]
				\node at (0,3.4) {(c) $\Gr(2,3)$, $a_*<a_1$};
				\draw[sol] (0,0)--(1.5,-2.0) node[below]{$[1,3]$};
				\draw[sol] (0,0)--(-0.9,2.0) node[above]{$[1,2]$};
				\draw[sol] (0,0)--(-2.3,1.05) node[left]{$[2,3]$};
				\node at (1.3,0.7) {$23$};
				\node at (-1.2,-0.9) {$12$};
				\node at (-1.25,1.3) {$13$};
			\end{scope}
			\begin{scope}[xshift=18.3cm]
				\node at (0,3.4) {(d) $\Gr(2,3)$, $a_*=a_k$};
				\draw[kink] (0,0)--(1.5,-2.0) node[below]{$[1,3]$};
				\draw[kink] (0,0)--(-0.9,2.0) node[above]{$[1,2]$};
				\draw[kink] (0,0)--(-2.3,1.05) node[left]{$[2,3]$};
				\node at (1.3,0.7) {$\ka_1$};
				\node at (-1.2,-0.9) {$\ka_3$};
				\node at (-1.25,1.3) {$\ka_2$};
			\end{scope}
		\end{tikzpicture}
		\caption{Soliton graphs for $M=3$ at $t=0$ (schematic; $x$ to the right, $y$ up). Thin lines are line-solitons, and thick lines are kinks. In (a) and (c), each region is labeled by its index set $I$ and carries $u_0^{[a_*]}(x+a_I)$. In (b) and (d), it is labeled by the mean of its wave. The dashed line in (b) is $\ell^*_{\{2\}}=\ell^*_{\{3\}}$.}
		\label{fig:graphs}
	\end{figure}

\begin{figure}[htbp]
		\centering
		\includegraphics[width=0.7\textwidth]{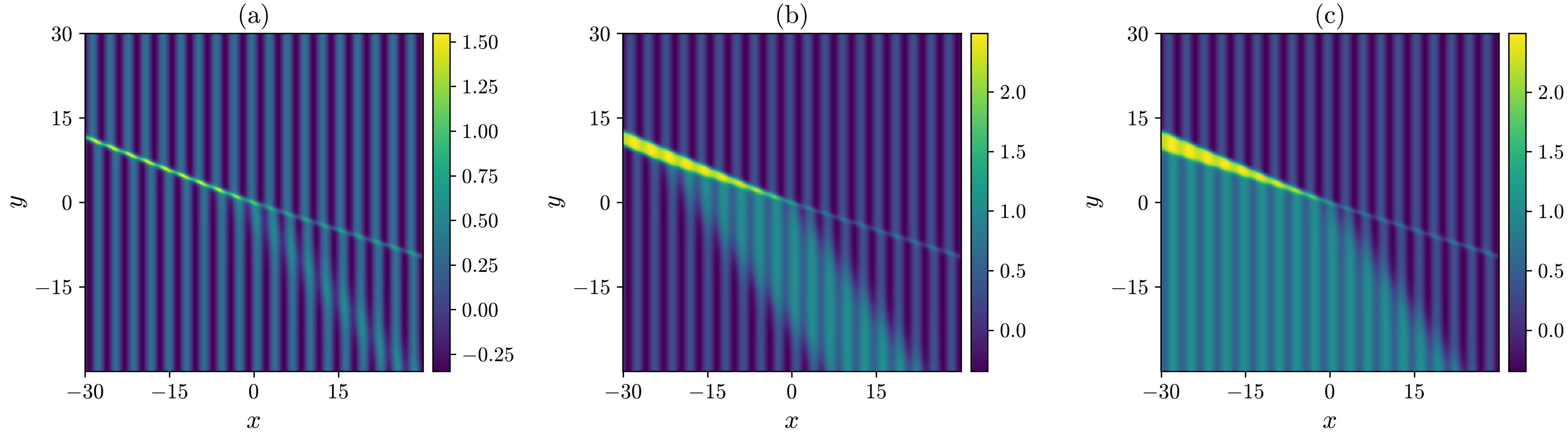}
		\caption{Solutions $u(x,y,0)$ in $\Gr(1,3)$; $A=(1,1,1)$, $(a_2,a_3)=(-0.9,-0.4)$, i.e.\ $(\ka_2,\ka_3)\approx(0.8008,2.3706)$, square lattice. (a) Y-type, $a_1=-1.4$, i.e.\ $\ka_1\approx0.1750$. (b) $\ka_1=10^{-6}$: the $[1,2]$- and $[1,3]$-solitons are table-top solitons, with $\log(c_2/c_1)\approx13.60$ and $\log(c_3/c_1)\approx14.70$. (c) The kink--soliton solution of Example \ref{ex:Y}, $a_1=-\pi/2$, i.e.\ $\ka_1=0$.}
		\label{fig:gr13}
	\end{figure}

\begin{figure}[htbp]
		\centering
		\includegraphics[width=\textwidth]{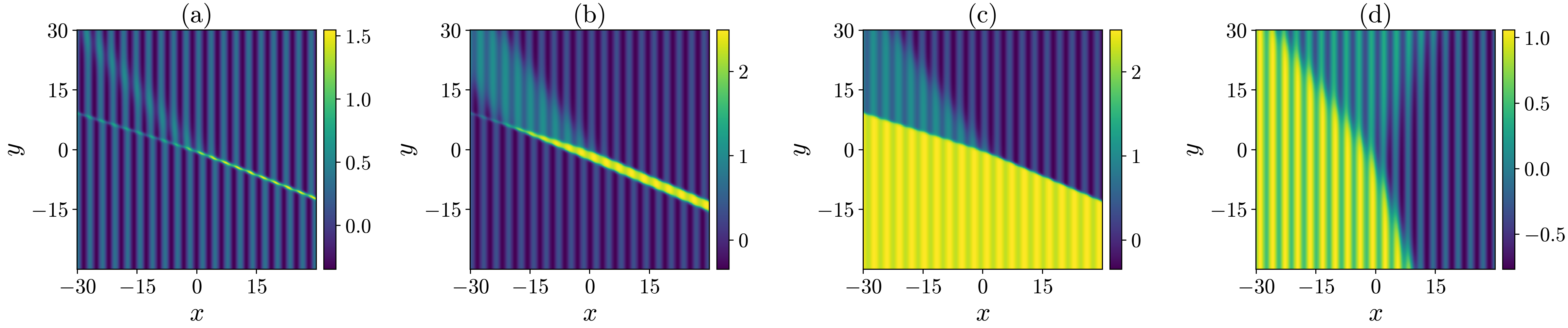}
		\caption{Solutions $u(x,y,0)$ in $\Gr(2,3)$; $\Delta_{12}=\Delta_{13}=\Delta_{23}=1$, square lattice. In (a)--(c), $(a_2,a_3)=(-0.9,-0.4)$ as in Fig.~\ref{fig:gr13}. (a) Dual Y-type, $a_1=-1.4$. (b) $\ka_1=10^{-6}$: the $[1,2]$- and $[1,3]$-solitons are table-top solitons. (c) Junction of kinks, $a_1=a_*$, i.e.\ $\ka_1=0$. (d) Junction of kinks at the interior point $a_*=a_2$, $(a_1,a_2,a_3)=(-2,-\pi/2,-0.9)$, i.e.\ $(\ka_1,\ka_2,\ka_3)\approx(-0.4633,0,0.8008)$.}
		\label{fig:gr23}
	\end{figure}

	For $M=3$, the soliton graph has three regions meeting at one point. At $t=0$, the edge $[i,j]$ is parallel to the line $x+s_{ij}\,y=0$ with $s_{ij}=(\beta_j-\beta_i)/(\ka_j-\ka_i)$, and $s_{12}<s_{13}<s_{23}$ by Lemma \ref{lem:kbO}(d). So the graphs for $\Gr(1,3)_{>0}$ and $\Gr(2,3)_{>0}$ are those of the Y-type KP soliton and of its dual \cite{BK03,CK09,Ko17} (Fig.~\ref{fig:graphs}(a),(c)). If $a_*<a_1$, all edges are line-solitons, and the phase shifts of the background add up at the vertex, $a_3-a_1=(a_2-a_1)+(a_3-a_2)$ (Figs.~\ref{fig:gr13}(a) and \ref{fig:gr23}(a)). We now let $a_*$ be one of the $a_j$.
	
	\begin{example}[Kink--soliton solution in $\Gr(1,3)$]\label{ex:Y}
		Let $A=(\Delta_1,\Delta_2,\Delta_3)$ with $\Delta_j>0$ and $a_1=a_*$, i.e.\ $0=\ka_1<\ka_2<\ka_3$. The edges $[1,2]$ and $[1,3]$ are kinks (Corollary \ref{cor:kink}), and the edge $[2,3]$ is a line-soliton on the background. In the region of $1$, $p_{\{1\}}\approx1$, and \eqref{eq:conv} gives
		\[
		u\approx p^*_{\{2\}}\,u_0^{[a_2]}(x+a_*)+p^*_{\{3\}}\,u_0^{[a_3]}(x+a_*).
		\]
		So the line $\ell^*_{\{2\}}=\ell^*_{\{3\}}$ divides this region into two parts, which carry the waves with means $\ka_2$ and $\ka_3$. This line is the edge $[2,3]$, continued beyond the vertex and shifted by $\log(c_3/c_2)$ in the phase. Thus the $[2,3]$-soliton does not end at the vertex. It goes on between the two kinks as a step between two periodic waves, which the KP solution does not see (Figs.~\ref{fig:graphs}(b) and \ref{fig:gr13}(c)). As $q\to0$, we obtain a resonant interaction of kinks and line-solitons on a constant background, of the type in \cite{Ch18}.
	\end{example}
	
	In $\Gr(2,3)_{>0}$, three kinks can meet. We state this for $\Gr(M-1,M)_{>0}$, since the proof is the same.
	
	\begin{proposition}\label{prop:gr23}
		Let $[A]\in\Gr(M-1,M)_{>0}$ with $M\ge2$.\\
		(a) The solution is regular if and only if $a_*\notin(a_1,a_M)$ or $a_*\in\{a_2,\dots,a_{M-1}\}$.\\
		(b) If $a_*=a_k$ for some $k$, then
		\begin{equation}\label{eq:junction}
			u=\sum_{m=1}^Mp_{[M]\setminus\{m\}}\,u_0^{[a_m]}(x+a_{[M]\setminus\{m\}}),
		\end{equation}
		and this solution does not depend on $k$.
	\end{proposition}
	\begin{proof}
		(a) For $a_*\notin(a_1,a_M)$, use Corollary \ref{cor:smooth}(i). If $a_*=a_k$, then $\Sc_*(A)$ has only one element, $[M]\setminus\{k\}$, and Theorem \ref{thm:reg} applies. Otherwise, put $I=[M]\setminus\{M\}$ and $J=[M]\setminus\{1\}$. Then $r_J=r_I+1$. On the line $y=t=0$, the $I$-term dominates $\tau_+$ as $x\to-\infty$, and the $J$-term as $x\to+\infty$. They have different signs, so $u$ has a pole on this line, as in Proposition \ref{prop:sharp}.
		
		(b) Let $a_*=a_k$. Then $F_1,\dots,F_{M-1}$ and $\rho=\Psi_{a_k}$ span the same space as $\Psi_{a_1},\dots,\Psi_{a_M}$. So $H_{M-1}$ is a constant multiple of $\Wr(\Psi_{a_1},\dots,\Psi_{a_M})$, and by Lemma \ref{lem:wr}
		\begin{equation}\label{eq:tau23}
			\tau_+=\mathrm{const}\cdot e^{\gamma x^2/2+\xi_1+\cdots+\xi_M}\,\Theta(x+a_1+\cdots+a_M).
		\end{equation}
		Only the constant depends on $k$, and $\tau_-$ does not depend on $a_*$. So $u$ does not depend on $k$. For $I=[M]\setminus\{m\}$, the logarithmic derivative of \eqref{eq:tau23} minus that of the $I$-term of $\tau_-$ is $\ka_m+\Lambda(x+a_I+a_m)-\Lambda(x+a_I)=u_0^{[a_m]}(x+a_I)$. Taking the average with the weights $p_I$, we obtain \eqref{eq:junction}.
	\end{proof}
	
	For $M=2$, this is the kink of Example \ref{ex:kink12}, which is the same for $a_*=a_1$ and $a_*=a_2$. For $M=3$, it is a Y-shaped junction of three kinks (Figs.~\ref{fig:graphs}(d) and \ref{fig:gr23}(c),(d)). The region of $[3]\setminus\{m\}$ carries the wave $u_0^{[a_m]}(x+a_{[3]\setminus\{m\}})$ with mean $\ka_m$, and none of the three waves is singled out as the background. Their Miura images are translates of $v_0$. For $y\gg0$, the wave with mean $\ka_2$ lies between a kink from mean $\ka_3$ to $\ka_2$ and a kink from $\ka_2$ to $\ka_1$. For $y\ll0$, these two kinks merge into one, and the jumps add up, $(\ka_3-\ka_2)+(\ka_2-\ka_1)=\ka_3-\ka_1$.
	
	\subsection{O-type solutions}\label{sec:O}
	We put the O-type solution of Example \ref{ex:bd} on the periodic background. Its phase shift and the polarity of its solitons need a new argument.
	
\begin{figure}[htbp]
		\centering
		\includegraphics[width=0.7\textwidth]{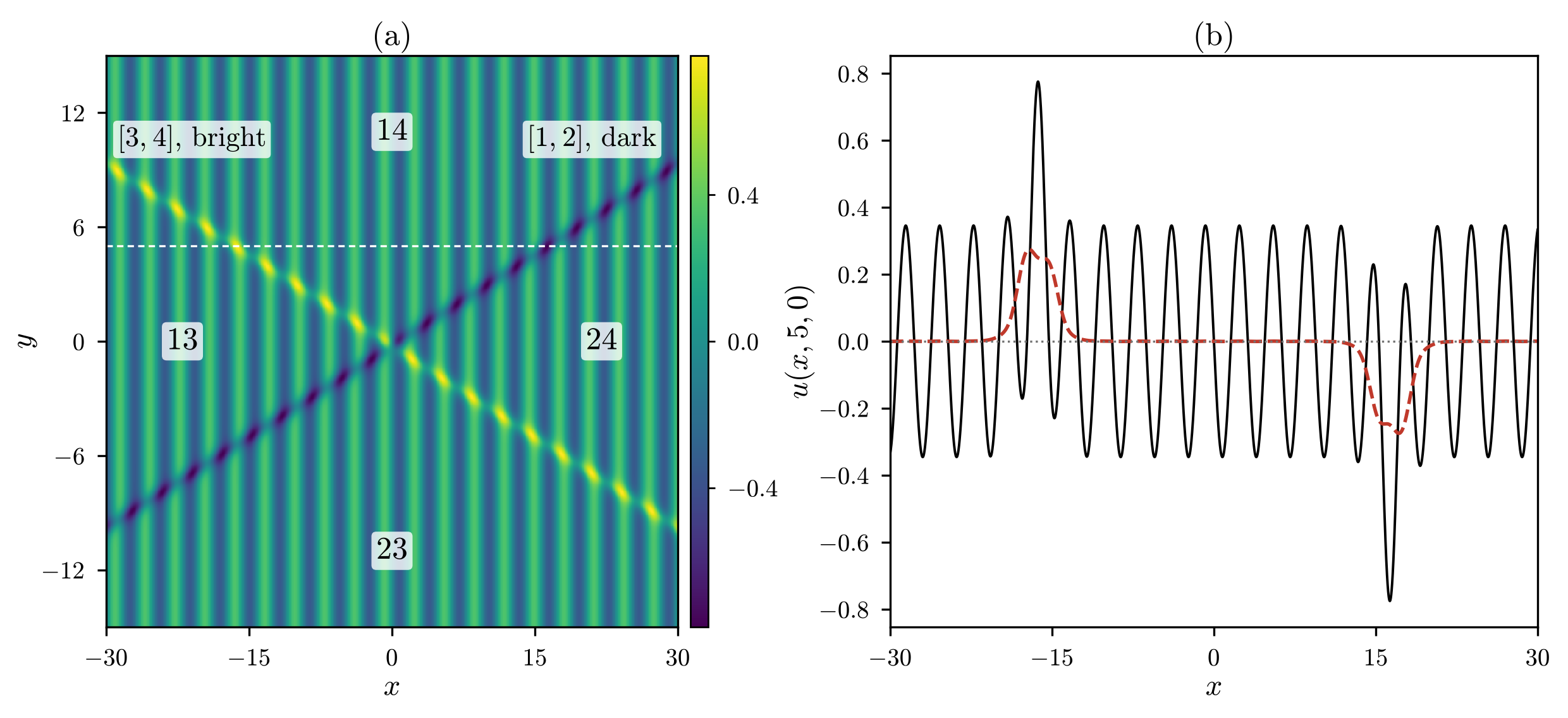}
		\caption{The O-type solution of Example \ref{ex:O}; $(a_1,a_2,a_3,a_4)=(-\pi+0.4,-\pi+0.9,-0.9,-0.4)$, i.e.\ $(\ka_1,\ka_2,\ka_3,\ka_4)\approx(-2.3706,-0.8008,0.8008,2.3706)$, $d_1=d_2=d_3=d_4=1$, square lattice. Here $\delta_{12}=-\delta_{34}\approx-1.099$, and the shift \eqref{eq:Ophase} is $0.287$. (a) $u(x,y,0)$; the label $ij$ marks the region of $\{i,j\}$. (b) $u$ on the dashed line $y=5$ (solid), and its average over one period $[x-L/2,x+L/2]$ (dashed). The average rises across the bright $[3,4]$-soliton and drops across the dark $[1,2]$-soliton.}
		\label{fig:otype}
	\end{figure}

	\begin{example}[O-type]\label{ex:O}
		Let $a_1<a_2<a_*<a_3<a_4$, i.e.\ $\ka_1<\ka_2<0<\ka_3<\ka_4$, and let $A$ be the matrix of Example \ref{ex:bd}. The solution is regular by Corollary \ref{cor:smooth}(ii). By Lemma \ref{lem:kbO}(d), $s_{12}<s_{23}<s_{34}$, so the $[1,2]$- and $[3,4]$-solitons cross (Fig.~\ref{fig:otype}(a)). The $[1,2]$-soliton is $u^{[1,2]}(x+a_3,y,t)$ on one side of the crossing and $u^{[1,2]}(x+a_4,y,t)$ on the other side. Likewise, the $[3,4]$-soliton is $u^{[3,4]}(x+a_1,y,t)$ and $u^{[3,4]}(x+a_2,y,t)$.
	\end{example}
	
	\begin{proposition}\label{prop:O}
		Let $a_1<a_2<a_3<a_4$, and let $A$ be the matrix of Example \ref{ex:bd}.\\
		(a) The solution is regular if and only if $a_*\notin(a_1,a_2)\cup(a_3,a_4)$.\\
		(b) Each of the two solitons is shifted at the crossing. The two $[1,2]$-edges lie on parallel lines, which differ by
		\begin{equation}\label{eq:Ophase}
			\log\frac{\Gamma_{\{1,3\}}\,\Gamma_{\{2,4\}}}{\Gamma_{\{1,4\}}\,\Gamma_{\{2,3\}}}=\log\frac{\Theta_1(a_3-a_1)\,\Theta_1(a_4-a_2)}{\Theta_1(a_4-a_1)\,\Theta_1(a_3-a_2)}>0
		\end{equation}
		in the phase $\xi_2-\xi_1$. The two $[3,4]$-edges lie on parallel lines, which differ by the same amount in the phase $\xi_4-\xi_3$.
	\end{proposition}
	\begin{proof}
		(a) If $a_*\notin(a_1,a_2)\cup(a_3,a_4)$, then $r_I$ is constant on $\Sc_*(A)$, and Theorem \ref{thm:reg} applies. Let $a_*\in(a_1,a_2)$. Then $r_{\{1,3\}}=1$ and $r_{\{2,4\}}=2$. On the line $y=t=0$, the $\{1,3\}$-term dominates $\tau_+$ as $x\to-\infty$, and the $\{2,4\}$-term as $x\to+\infty$. So $u$ has a pole on this line, as in Proposition \ref{prop:gr23}. The case $a_*\in(a_3,a_4)$, with $r_{\{1,3\}}=0$ and $r_{\{2,4\}}=1$, is the same.
		
		(b) The two $[1,2]$-edges lie on the lines $\ell_{\{2,3\}}=\ell_{\{1,3\}}$ and $\ell_{\{2,4\}}=\ell_{\{1,4\}}$, and the two $[3,4]$-edges on $\ell_{\{1,4\}}=\ell_{\{1,3\}}$ and $\ell_{\{2,4\}}=\ell_{\{2,3\}}$. Since $\Delta_{\{i,j\}}=d_id_j$, the constants $d_j$ cancel in the difference, and we obtain \eqref{eq:Ophase} in both cases. By \eqref{eq:A-sigma}, $(\log\Theta_1)''=-\wp-\gamma$. This is negative on $(0,L)$, since $\wp$ is even and $\gamma+\wp=\ka'>0$ on $(-L,0)$ by the proof of Lemma \ref{lem:kbO}. So $\log\Theta_1$ is strictly concave on $(0,L)$. Since $(a_3-a_1)+(a_4-a_2)=(a_4-a_1)+(a_3-a_2)$, and $a_3-a_1$ and $a_4-a_2$ lie strictly between $a_3-a_2$ and $a_4-a_1$, the shift \eqref{eq:Ophase} is positive.
	\end{proof}
	
	As $q\to0$, \eqref{eq:Ophase} becomes the phase shift of Example \ref{ex:bd}, with $\ka_0(a_j)$ in place of $\ka_j$ (Remark \ref{rem:vdm}). At $a_*=a_1$ and $a_*=a_2$, the $[1,2]$-edges are kinks, and at $a_*=a_3$ and $a_*=a_4$, the $[3,4]$-edges are kinks.
	
	In Example \ref{ex:bd}, the $[1,2]$-soliton is dark and the $[3,4]$-soliton is bright. On the periodic background, we compare the mean of $u$ along a soliton with the mean $\ka_*$ of the background. For a line-soliton $u^{[i,j]}$ (Definition \ref{def:ij}), put $\delta_{ij}=\log(c_j/c_i)$. By \eqref{eq:ij}, $u^{[i,j]}=\ka_*+F(x,\eta)$, where $F(s,\eta)$ is $L$-periodic in $s$.
	
	\begin{lemma}\label{lem:pol}
		(a) The function $c(a)=|B(a,a_*)|$ is strictly decreasing on $(-L,a_*)$ and strictly increasing on $(a_*,0)$.\\
		(b) For every $\eta$, the mean $\frac1L\int_0^LF(s,\eta)\,ds$ has the sign of $\delta_{ij}$.
	\end{lemma}
	\begin{proof}
		(a) By \eqref{eq:A-sigma}, $B(a,a_*)=e^{\gamma aa_*}\sigma(a_*-a)/(\sigma(a)\sigma(a_*))$, as in the proof of Lemma \ref{lem:two}. Hence
		\[
		\frac{d}{da}\log c(a)=\gamma a_*-\zeta(a)+\zeta(a-a_*)=\ka(a)-\ka(a-a_*),
		\]
		where $\ka(s)=\gamma s-\zeta(s)$ is $L$-periodic. If $a<a_*$, then $a$ and $a-a_*$ lie in $(-L,0)$, and $a<a-a_*$. If $a>a_*$, then $a$ and $a-a_*-L$ lie in $(-L,0)$, and $a>a-a_*-L$. Since $\ka$ is increasing on $(-L,0)$ (Lemma \ref{lem:kbO}(a)), the derivative is negative in the first case and positive in the second.
		
		(b) Let $S(z)=1/(1+e^{-z})$ and $g(s)=\log\{\Theta(s+a_j)/\Theta(s+a_i)\}$. Let $G(s,\eta)$ be the logarithm in \eqref{eq:ij}, with $x=s$. Then $G$ is $L$-periodic in $s$, $F=\partial_sG+(\ka_j-\ka_i)\,\partial_\eta G$, and
		\[
		\partial_\eta G=S\big(\eta+\delta_{ij}+g(s+a_*)\big)-S\big(\eta+g(s)\big).
		\]
		The mean of $\partial_sG$ over a period is zero, and the shift $s\mapsto s+a_*$ does not change the mean. So the mean of $F(\cdot,\eta)$ is $\ka_j-\ka_i>0$ times the mean of $S(\eta+\delta_{ij}+g(s))-S(\eta+g(s))$. Since $S$ is increasing, this has the sign of $\delta_{ij}$.
	\end{proof}
	
	If $\beta_i\ne\beta_j$, then $\ka_*+F(\cdot,\eta)$ is $u^{[i,j]}$ along the line $\eta=\mathrm{const}$. So, along the soliton, the mean of $u$ is above $\ka_*$ if $\delta_{ij}>0$ and below $\ka_*$ if $\delta_{ij}<0$. We call the line-soliton \emph{bright} or \emph{dark}, accordingly. By Lemma \ref{lem:pol}(a), it is dark if $a_i<a_j<a_*$ and bright if $a_*<a_i<a_j$. Hence, in Example \ref{ex:O}, the $[1,2]$-soliton is dark and the $[3,4]$-soliton is bright, as on the constant background (Fig.~\ref{fig:otype}(b)).

	\section{Concluding remarks}\label{sec:con}
	We have constructed $\Gr(N,M)$ soliton solutions of the mKP equation on the Lam\'e background. The product formula for Wronskians of elliptic exponentials makes $\tau_\pm$ Pl\"ucker-type sums with positive factors, up to explicit signs, as for KP solitons. This gives a regularity criterion, which is sharp for $\Gr(1,M)_{>0}$ and $\Gr(M-1,M)_{>0}$. The solution is a convex combination of periodic waves, and its shape is read off from the soliton graph of $\tau_-$, together with that of $\tau_+$, whose edges are moved parallel to themselves.

	For $\Gr(1,M)_{>0}$, kinks appear exactly on the boundary $a_*\in\{a_1,a_M\}$ of the regularity domain. They connect periodic waves with different means whose Miura images agree up to translation. Near this boundary, the line-solitons that turn into kinks are table-top solitons with plateau width $\log\frac{1}{\ka_1-\ka_*}+O(1)$, and the kinks are their limits. For $\Gr(2,3)_{>0}$, the interior point $a_*=a_2$ is also regular, and there the solution is a Y-shaped junction of three kinks between periodic waves with the means $\ka_1,\ka_2,\ka_3$. For an O-type family in $\Gr(2,4)_{\ge0}$, the criterion is again sharp (Section \ref{sec:O}). Every line-soliton is dark if its two parameters lie to the left of $a_*$, and bright if they lie to the right.

	Several problems remain open. One is a necessary and sufficient condition for regularity when $2\le N\le M-2$. Another is the classification of the soliton graphs in $\Gr(N,M)_{\ge0}$ in terms of \cite{KW14}. The interactions of several line-solitons and kinks, such as the solutions in $\Gr(2,4)_{>0}$, solutions with complex parameters, and the relation to the elliptic mKP hierarchy of \cite{SF26} also remain to be studied. Finally, the defocusing mKdV equation, the $y$-independent reduction of the mKP equation (Remark \ref{rem:mkdv}), is a model of nonlinear waves in fluids and crystals (see e.g.,\ \cite{MP24} and the references therein), and it would be interesting to understand the physical meaning of kinks between two periodic waves.

	\appendix
	\section{Weierstrass and theta functions}\label{app:theta}
	We collect the formulas used in the text, with references to \cite{DLMF}; see also \cite{WW27,Ak90}. Our $\omega_2$ is $\omega_3$ in \cite{DLMF}. Recall that $q=e^{\mathrm{i}\pi\omega_2/\omega_1}$. The theta functions are \cite[(20.2.1), (20.2.4)]{DLMF}
	\[
	\vartheta_1(z)=2\sum_{n\ge0}(-1)^nq^{(n+1/2)^2}\sin\big((2n+1)z\big),\qquad \vartheta_4(z)=1+2\sum_{n\ge1}(-1)^nq^{n^2}\cos(2nz) .
	\]
	With $\alpha=\pi/(2\omega_1)$ and $\gamma=\zeta(\omega_1)/\omega_1$, we put $\Theta_1(z)=\vartheta_1(\alpha z)$ and $\Theta(z)=\vartheta_4(\alpha z)$ as in Section \ref{sec:pre}, so that $\Theta_1^{(k)}(z)=\alpha^k\vartheta_1^{(k)}(\alpha z)$. Then (see \cite[(23.6.9), (23.2.8), (23.6.8), (20.2.14)]{DLMF})
	\begin{align}
		&\sigma(z)=\frac{e^{\gamma z^2/2}\,\Theta_1(z)}{\Theta_1'(0)},\qquad \zeta(z)=\gamma z+\frac{\Theta_1'(z)}{\Theta_1(z)},\qquad \gamma=-\frac{\Theta_1'''(0)}{3\,\Theta_1'(0)},\label{eq:A-sigma}\\
		&\Theta_1(s+\omega_2)=\mathrm{i}\,q^{-1/4}e^{-\mathrm{i}\alpha s}\,\Theta(s).\label{eq:A-shift}
	\end{align}
	With $z=x+\omega_2$, \eqref{eq:A-sigma} and \eqref{eq:A-shift} give
	\begin{equation}\label{eq:A-zeta}
		\zeta(x+\omega_2)=\gamma(x+\omega_2)-\mathrm{i}\alpha+\Lambda(x),\qquad \frac{\sigma(z+a)}{\sigma(z)}=e^{\gamma az+\gamma a^2/2-\mathrm{i}\alpha a}\,\frac{\Theta(x+a)}{\Theta(x)} .
	\end{equation}
	Hence the Hermite solution of the Lam\'e equation is
	\begin{equation}\label{eq:A-hermite}
		\frac{\sigma(z+a)}{\sigma(z)\sigma(a)}\,e^{-\zeta(a)z}=\frac{e^{\gamma a^2/2-\mathrm{i}\alpha a+\ka(a)\omega_2}}{\sigma(a)}\;e^{\ka(a)x}\,\frac{\Theta(x+a)}{\Theta(x)},
	\end{equation}
	and $u_0^{[a]}(x)=\zeta(z+a)-\zeta(z)-\zeta(a)$. Using $\wp=-\zeta'$ \cite[(23.2.7)]{DLMF}, the parameters \eqref{eq:kbO} are
	\begin{equation}\label{eq:A-kbO}
		\ka(a)=-\frac{\Theta_1'(a)}{\Theta_1(a)},\qquad \beta(a)=-\gamma-\big(\log|\Theta_1|\big)''(a),\qquad \Omega(a)=2\big(\log|\Theta_1|\big)'''(a).
	\end{equation}
	The addition formula \cite[(23.10.2)]{DLMF} and the Frobenius--Stickelberger identity \cite[(23.10.6)]{DLMF}, \cite{FS80} used in Lemma \ref{lem:psi} are
	\begin{equation}\label{eq:A-add}
		\zeta(z+a)-\zeta(z)-\zeta(a)=\frac{\wp'(z)-\wp'(a)}{2\,(\wp(z)-\wp(a))},
	\end{equation}
	\begin{equation}\label{eq:A-fs}
		\big(\zeta(z+a)-\zeta(z)-\zeta(a)\big)^2=\wp(z+a)+\wp(z)+\wp(a).
	\end{equation}
	As $q\to0$, we have $\Theta_1(s)\sim2q^{1/4}\sin(\alpha s)$, $\Theta\to1$ and $\gamma\to\alpha^2/3$, which give the limits in Remark \ref{rem:vdm}. For the square lattice $\omega_1=\pi/2$, $\omega_2=\mathrm{i}\pi/2$, we have $L=\pi$, $\alpha=1$, $q=e^{-\pi}$, and the Legendre relation \cite[(23.2.14)]{DLMF} gives $\gamma=1/\pi$. The values of $\wp$ at the half-periods are $e_1=\wp(\omega_1)\approx0.6966$, $e_2=\wp(\omega_1+\omega_2)=0$ and $e_3=\wp(\omega_2)=-e_1$, and the Lam\'e potential $v_0(x)=2\wp(x+\omega_2)$ takes values in $[-2e_1,0]$ (Fig.~\ref{fig:bg}(a)). For $a_*=-L/2$, we have $\beta_*=e_1$.
	
	\section{Proof of Lemma \ref{lem:crum}}\label{app:crum}
	The argument is the standard one for the Darboux--Crum transformation \cite{Cr55,MS91}. We work on $U$, and consider differential operators in $x$ whose coefficients are real-analytic functions of $(x,y,t)$. Let
	\[
	\mathcal T f=\frac{\Wr(f_1,\dots,f_N,f)}{W}=\partial_x^N+d_1\partial_x^{N-1}+d_2\partial_x^{N-2}+\cdots+d_N .
	\]
	Expanding the Wronskian along the last column, we have $d_1=-W_x/W$. We write $d_k=0$ for $k>N$, and $'=\partial_x$.
	
	\emph{Step 1.} If an operator $\mathcal P$ satisfies $\mathcal Pf_j=0$ for $j=1,\dots,N$, then $\mathcal P=\mathcal Q\mathcal T$ for an operator $\mathcal Q$. Indeed, since $\mathcal T$ is monic, we can write $\mathcal P=\mathcal Q\mathcal T+\mathcal R$ with $\mathrm{ord}\,\mathcal R<N$. Then $\mathcal Rf_j=0$ for all $j$, and since the matrix $(\partial_x^if_j)_{0\le i<N,\,1\le j\le N}$ is invertible, all the coefficients of $\mathcal R$ vanish.
	
	\emph{Step 2.} Let $\mathcal T_y$ be the operator whose coefficients are the $y$-derivatives of those of $\mathcal T$. Differentiating $\mathcal T f_j=0$ in $y$ and using \eqref{eq:lax0}, we have $(\mathcal T_y+\mathcal T \mathcal B_2)f_j=0$. By Step 1, $\mathcal T_y+\mathcal T \mathcal B_2=\tilde{\mathcal B}_2\mathcal T$, where $\tilde{\mathcal B}_2=\partial_x^2+m_1\partial_x+m_0$ since $\mathrm{ord}\,\mathcal T_y<N$. We compare the coefficients of $\partial_x^{N+1}$, $\partial_x^N$ and $\partial_x^{N-1}$, using $\partial_x^2\circ f=f\partial_x^2+2f'\partial_x+f''$, $\partial_x^3\circ f=f\partial_x^3+3f'\partial_x^2+3f''\partial_x+f'''$ and $\partial_x^N\circ v_0=v_0\partial_x^N+Nv_0'\partial_x^{N-1}+\cdots$. This gives $m_1=0$, $m_0=-v_0-2d_1'$, and
	\begin{equation}\label{eq:B-rel}
		\partial_yd_1=d_1''+2d_2'-2d_1d_1'+Nv_0' .
	\end{equation}
	Hence $\tilde{\mathcal B}_2=\partial_x^2-\tilde v$ with $\tilde v=v_0+2d_1'=v_0-2\partial_x^2\log|W|$.
	
	\emph{Step 3.} In the same way, $\mathcal T_t+\mathcal T \mathcal B_3=\tilde{\mathcal B}_3\mathcal T$ with $\tilde{\mathcal B}_3=-4\partial_x^3+n_2\partial_x^2+n_1\partial_x+n_0$. Comparing the coefficients of $\partial_x^{N+2}$, $\partial_x^{N+1}$ and $\partial_x^N$, we obtain $n_2=0$, $n_1=6v_0+12d_1'=6\tilde v$, and
	\[
	n_0=12d_1''+12d_2'-12d_1d_1'+(6N+3)v_0' .
	\]
	By \eqref{eq:B-rel}, $n_0=6d_1''+6\,\partial_yd_1+3v_0'=3\tilde v_x+3\tilde V$ with $\tilde V=2\,\partial_yd_1=-2\partial_x\partial_y\log|W|$. Hence $\tilde{\mathcal B}_3=-4\partial_x^3+6\tilde v\partial_x+3(\tilde v_x+\tilde V)$.
	
	\emph{Step 4.} Let $\varphi=\mathcal T f$. Then $\partial_y\varphi=\mathcal T_yf+\mathcal T \mathcal B_2f=\tilde{\mathcal B}_2\varphi$ and $\partial_t\varphi=\mathcal T_tf+\mathcal T \mathcal B_3f=\tilde{\mathcal B}_3\varphi$, which is \eqref{eq:lax} with $v=\tilde v$ and $V=\tilde V$. \hfill$\square$

	\section*{Funding}
	One of the authors (G.H.) is supported by the China Scholarship Council, and another author (C.L.) is supported by the National Natural Science Foundation of China (Grant No. 12671299).
	
	\section*{Declaration}
     \begin{itemize}
	\item \textbf{Competing interest}: The authors declare that they have no known competing financial interests or personal relationships that could have appeared to influence the work reported in this paper.
	\item \textbf{Data availability}: No data was used for the research described in the article. The code used for the figures and for the numerical verification of the formulas is available from the corresponding author on request.
	\item \textbf{Declaration of AI use}: We used ChatGPT 6.3 (OpenAI) and Claude Opus 5.5 and 5.6 (Anthropic) to help revise and reorganize the exposition, develop and draft some arguments in Sections 2–4, and generate or check code for some figures. All AI-assisted outputs were independently reviewed, validated and critically assessed by the authors, who take full responsibility for the content of this paper.
   \end{itemize}

\end{document}